\documentclass[a4paper,USenglish,numberwithinsect]{lipics-v2021}
\pdfoutput=1
\usepackage[ruled]{algorithm}
\usepackage{algpseudocode}
\usepackage{pgfplots}
\usepackage{dsfont}
\pgfplotsset{compat=1.18}
\newtheorem{maintheorem}{Main Theorem}
\newcommand{\eps}{\varepsilon}
\newcommand{\veca}{\boldsymbol{\alpha}}
\title{Stable Multi-Principal Contracts}
\author{Tamar Lachover}
{Technion -- Israel Institute of Technology, Haifa, Israel}
{tamarla@campus.technion.ac.il}
{https://orcid.org/0009-0001-5563-6482}{}

\author{Hadas {Shachnai}}{
Technion -- Israel Institute of Technology, Haifa, Israel}
{hadas@cs.technion.ac.il}
{https://orcid.org/0000-0002-6645-4350}{}

\author{Inbal {Talgam-Cohen}}
{Tel Aviv University, Tel Aviv, Israel}
{inbaltalgam@gmail.com}
{https://orcid.org/0000-0002-2838-3264}
{}

\authorrunning{T. Lachover, H. Shachnai, and I. Talgam-Cohen}
\Copyright{Tamar Lachover, Hadas Shachnai, and Inbal Talgam-Cohen}

\EventEditors{Yuval Ishai}
\EventNoEds{1}
\EventLongTitle{18th Innovations in Theoretical Computer Science Conference (ITCS 2027)}
\EventShortTitle{ITCS 2027}
\EventAcronym{ITCS}
\EventYear{2027}
\EventDate{January 12--15, 2027}
\EventLocation{University of California, Berkeley, CA, USA}
\EventLogo{}
\SeriesVolume{402}
\ArticleNo{130}

\hideLIPIcs
\nolinenumbers

\AtBeginDocument{\colorlet{lipicsYellow}{white}}
\begin{document}
\maketitle
\hypersetup{pdfsubject={}}
% ===== Source: abstract.tex =====
\begin{abstract}

We introduce a model of multi-principal combinatorial contracts, inspired by the common agency framework of Bernheim and Whinston [ECMA'86]. A set of principals jointly incentivize a single agent, by noncooperatively offering linear contracts. %
The principals can have competing or complementary interests, and the agent may choose any subset of the principals to accommodate. For each selected subset, every principal receives a reward, while the agent's utility depends on the shares specified by the principals' contracts, the resulting rewards, and the cost associated with the selected subset. %
Our goal is to design contracts between the principals and the agent that both incentivize the agent and induce a stable equilibrium among the principals, while maximizing the principals' collective utility. %
    
We distinguish between two settings in our model: the \textit{symmetric} reward setting, in which all principals receive the same reward for \textit{any} selected subset of principals, and the \textit{non-symmetric} setting, where each principal receives an individual reward. 
In the symmetric setting, we develop a polynomial-time equilibrium-filtering algorithm that computes optimal stable multi-principal contracts for several broad classes of reward functions, including gross substitutes and generalizations. In contrast, for submodular rewards, we show there is no polynomial-time algorithm with value-oracle access that can guarantee a $1/3$-approximation unless $\mathrm{P}=\mathrm{NP}$. 
In the non-symmetric setting, we show that  computing optimal contracts is NP-hard already for additive rewards. We then focus on natural special cases of additive rewards, for which we develop polynomial-time optimal algorithms.
Our results provide a first step towards a computational study of multi-principal contracts and common agency.

\end{abstract}

% ===== Source: intro.tex =====
\section{Introduction}
\label{sec:intro}

Contract theory is a central topic in microeconomics, studying how incentives can be designed between a principal and an agent. In the classical principal-agent model, originating in the work of Holmstr\"om~\cite{holmstrom1979moral} and Grossman and Hart~\cite{grossman1983analysis}, a principal delegates a task to an agent whose actions are costly and not directly observable. The principal therefore offers a contract that aligns the agent's incentives with its own objective. The central difficulty is that the agent privately chooses an action that maximizes its own utility. Via the contract, the principal seeks to induce an action that maximizes the principal's utility given the agent's response.

Algorithmic contract theory has extended this basic model in several directions. One line of work considers agents with combinatorial action spaces, where a single agent may choose a subset of costly actions rather than a single action, or combinatorial outcome spaces, where the agent's performance is measured on multiple dimensions. Another line studies settings in which a single principal interacts with multiple agents, whose actions may jointly determine the principal's reward. These extensions introduce richer combinatorial and strategic structure on the agent side, while retaining a single contracting principal.

In this paper we study a different extension: several strategic principals simultaneously incentivize a single common agent. Multi-principal contracting is known in economics as \emph{common agency}, introduced by Bernheim and Whinston~\cite{bernheim1986common}. Such settings arise naturally when several stakeholders are influenced by the decisions of the same agent. As a motivating example, consider a company that maintains a website for several product lines. Each product department requests a feature that benefits its product and independently determines how strongly to incentivize a shared developer to implement it. Facing the costs of %
effort, the developer chooses which departments' requested features to implement. Importantly, the value to each department may depend on the entire set of implemented features: features requested by other departments may increase traffic, enable cross-selling, or complement its own feature. A similar structure arises when several organizational units at a company or university share access to an %
AI agent, 
with each unit independently incentivizing the execution of its task, while its value may depend on the full set of executed tasks (e.g., since tasks share infrastructure, reuse common resources, or substitute one another).%
\footnote{Interestingly, Microsoft has recently recognized the shortcomings of working with an AI agent in team settings as a critical area of the AI frontier; see \url{https://www.microsoft.com/en-us/research/academic-program/ai-and-the-new-future-of-work-cfp-spring-2026/}.}

Our model blends the combinatorial structure of algorithmic contracts with the strategic interaction of common agency. There is a set of principals, each of whom simultaneously and noncooperatively offers a linear contract $\alpha_i\in[0,1]$, specifying the fraction $\alpha_i$ of its realized reward that it will pay the agent. The agent then chooses a subset $S$ of principals to work for. The selected subset imposes a cost $c_S$ on the agent, while principal $i$ receives a reward $f_i(S)$. %
Thus, different principals may benefit from the same agent decision, and the incentives offered by one principal may affect the utility of the others through the agent's choice.

The main difficulty introduced by multiple principals is that contractual implementation of the agent's actions is no longer sufficient. A contract vector may incentivize the agent to choose a subset, yet be unstable because one principal can profitably change its contract, potentially changing the agent's response. We therefore require a \emph{stable} solution (also referred to as \emph{outcome} of the game among the principals): the desired subset must be implemented by the agent, and no principal can benefit from a unilateral deviation, taking into account the agent's resulting response.

We view the principals as different divisions or stakeholders of a single company or collective. We define the \emph{collective (or company) utility} %
as the sum of the principals' utilities. However, since each principal %
controls only its own contract, an outcome that maximizes the company utility may not be sustainable under the principals' individual incentives. Our goal is therefore to maximize the company utility among stable (equilibrium) outcomes. %

Due to the discontinuity of the agent's response, we are able to show that stable solutions do not always exist, even in simple instances (see Proposition~\ref{prop:no-stable-outcome}).
Even when they do exist, 
stability fundamentally distinguishes our problem from previously-studied single-principal combinatorial contracts. %
This holds even under the natural assumption that the principals are symmetric stakeholders; %
the straightforward reduction to a single-principal combinatorial-action problem fails as it does not preserve equilibrium.
Algorithmically, verifying stability requires ruling out a continuum of unilateral deviations, each of which may change the agent's combinatorial best response.
These features give rise to the computational problem studied in this paper: characterizing %
company-optimal, stable contracts and understanding when they can be computed efficiently.

\subsection{Our Contribution}
We propose a multi-principal model of combinatorial contracts that captures scenarios where a team of principals delegates the execution of a project to an agent. Within this model, we study the design of optimal stable contracts from a computational perspective. We establish non-trivial positive computational results as well as hardness results, while exploring the interesting relation to multi-action combinatorial contracts.

\subparagraph*{A model of multi-principal contracts}
In our model, a set of principals, $P= \{ 1, \ldots , n\}$, jointly incentivize an agent. The agent can choose any subset $S \subseteq P$ of principals to work for. Each subset $S$ has a cost $c_S\ge 0$ for the agent. Each principal $i\in P$ has a reward function
$f_i:2^P\rightarrow \mathbb{R}_{\ge 0}$,
where \(f_i(S)\) is the reward of principal $i$ when the agent chooses the subset $S$. While our basic model assumes {\em symmetric} reward functions for the principals, by which we mean that $f_i=f_{i'}$ for every two principals $i,i'$, we consider also the {\em non-symmetric} setting, where each principal receives an individual reward. Note that even in the symmetric case, the reward functions are \emph{not} required to be symmetric set functions, i.e., they may treat different principals differently. %

After the principals simultaneously offer linear contracts, the agent chooses for the given contract vector $\veca$ a subset of principals that maximizes the difference between the total transferred rewards and the cost for the agent.\footnote{See the formal definitions in Section~\ref{sec:prels}.} For a selected subset $S \subseteq P$ and a contract vector $\veca$, each principal $i$ has a utility $(1 - \alpha_i) f_i(S)$. Viewing the principals as stakeholders of a single company or venture, our goal is to design contracts between the principals and the agent that both incentivize the agent and induce an equilibrium among the principals, while maximizing the company's utility. %

\subparagraph*{Departure from previously studied combinatorial contracts}

Our results point to an interesting relation between the symmetric multi-principal model  and the extensively-studied, single-agent multi-action contract model. 
Specifically, we show (in Section \ref{sec:symmetric}) that in the symmetric setting it suffices to consider solutions in which all principals offer the {\em same} contract. This would seem to suggest that the symmetric setting can be reduced to the single-principal combinatorial-action contract design problem, by replacing the reward function \(f\) with
\(nf\). This captures the agent's implementation constraint and the company objective, however, it does not capture principals' equilibrium.
We show that the stability requirement makes our contract problem inherently different already in this setting, namely, a reduction to the single-principal setting may lead to a solution with high company utility, which is unstable (see Example~\ref{ex:example_SAMA}). %

\begin{example}[Single-Principal vs. Multi-Principals]
\label{ex:example_SAMA}
 Consider a simple additive instance with \(n=2\), \(f(\{1\})=10\), \(f(\{2\})=4\), \(c_{\{1\}}=5\), and \(c_{\{2\}}=3.2\). By additivity, $f(\{1,2\})=14$ and $c_{\{1,2\}}=8.2$.
For a contract vector $\veca=(\alpha_1,\alpha_2)$, let $A=\alpha_1+\alpha_2$ denote the total contract level.
In the symmetric setting, the agent's utility from a subset $S$ depends only on $A$ and is $Af(S)-c_S$.
The relevant total contract thresholds are \(0.5\) and
\(0.8\): for total contract level \(A\le0.5\), the agent can choose
\(\emptyset\); for \(0.5\le A\le0.8\), it can choose \(\{1\}\); and for
\(A\ge0.8\), it can choose \(\{1,2\}\).

In the symmetric setting, both the agent's utility and the company utility depend
only on the total contract level \(A\). Thus, for \(n=2\), it is natural to consider
a single principal with reward function \(g=2f\) and contract
\(\alpha=A/2\): this preserves the agent utility and the company utility for every
subset.

Under this reduction, implementing \(\{1\}\) uses \(\alpha=0.25\) and gives
single-principal utility
$(1-0.25)g(\{1\})=15,$
while implementing \(\{1,2\}\) uses \(\alpha=0.4\) and gives single-principal utility $(1-0.4)g(\{1,2\})=16.8.$

Hence the reduced single-principal problem chooses \(\{1,2\}\).

In the symmetric multi-principal model, the corresponding outcome
\(((0.4,0.4),\{1,2\})\) has company utility
$2(1-0.4)f(\{1,2\})=16.8,$
but it is not stable. One principal can deviate to \(\alpha'=0.1\), while
the other keeps offering \(0.4\). The new total contract level is \(0.5\), so
\(\{1\}\) is implementable. The deviating principal's utility becomes
$(1-0.1)f(\{1\})=9,$
compared to its current utility
$(1-0.4)f(\{1,2\})=8.4.$
Therefore the deviation is profitable.

In contrast, the symmetric outcome
\(((0.25,0.25),\{1\})\) is stable. Its company utility is $2(1-0.25)f(\{1\})=15,$
and each principal's current utility is \((1-0.25)f(\{1\})=7.5\). At this contract,
\(\emptyset\) is also a best response, but it gives each principal utility \(0\).
Any deviation down induces \(\emptyset\), giving the deviating principal utility
\(0\). Any deviation up that keeps \(\{1\}\) implementable only decreases the
deviating principal's utility. Any deviation up that reaches \(\{1,2\}\) requires
\(\alpha'\ge0.55\), giving deviating principal utility at most
$(1-0.55)f(\{1,2\})=6.3<7.5.$
Thus, the single-principal reduction gives the right implementation candidates,
but an additional principals' equilibrium check is essential.

\end{example}

\subparagraph*{Computing optimal contracts}
Our main positive result is for the symmetric rewards setting, where the rewards come from a wide set of functions, including, gross substitutes, supermodular rewards, ultra valuations, GSC, GSC+, and the intersection of \(\Delta\)-substitutes and ASC. 

\begin{maintheorem}
In the symmetric setting, an optimal stable solution, if one exists, can be computed in polynomial time for classes of reward and cost functions for which the corresponding single-principal combinatorial-action problem has only polynomially-many critical values, and admits polynomial-time demand queries.
\end{maintheorem}

A fundamental property of the symmetric setting is that for any stable outcome $(\veca,S)$, there exists a stable outcome $(\bar{\veca},S)$ in which all principals commit to an equal share; that is, $\bar{\alpha}_i=\frac{\sum_{i \in P} \alpha_i}{n}$. This property (formalized as Lemma~\ref{lem:equal-share}) makes it possible to consider only {\em equal-share} contracts. 
Our analysis relies on the notion of {\em demand regions}. For any subset $S \subseteq P$, its demand region $I(S)$ is the set of \emph{total contract levels} at which the agent can be incentivized to choose $S$, where the contract level $A$ is the sum of shares, i.e., $A = \sum_{i \in P} \alpha_i$. %

The key algorithmic step underlying our positive result for symmetric contracts is to exploit these regions to verify the principals' equilibrium constraints. This verification is nontrivial: even after fixing a candidate $(A,S)$, each principal may deviate to any contract $\alpha'\in[0,1]$. Thus, at first glance, verifying equilibrium requires considering infinitely many possible deviations.
We show that this is not necessary. A deviation matters only through the demand region it reaches. Inside one fixed %
demand region, the selected subset 
does not change, so the deviating principal gets the highest utility by choosing the smallest valid contract that reaches this region. Therefore, it suffices to check one representative deviation for each %
demand region. This gives a polynomial-time equilibrium filter if all %
demand regions can be enumerated and evaluated in polynomial time, which holds for the above set of reward functions.

For cases beyond these reward classes, %
we show that the problem becomes hard to approximate, already for submodular functions. 

\begin{maintheorem}
For submodular functions in the symmetric setting with additive costs, there is no polynomial-time $1/3$-approximation for an optimal stable outcome, unless $P=NP$.
\end{maintheorem}

This difficulty of the symmetric model motivates our study of {\em relaxed stability}. We show that a standard additive $\epsilon$-relaxation of the principals' equilibrium constraints leads to a positive approximation result in the symmetric setting under demand-oracle access. Our result applies to every bounded reward function (see Theorem~\ref{thm:relaxed-stability-approx}). %

Our main result for the non-symmetric model points to a substantial difference from the symmetric model: we establish hardness even for additive reward functions.

\begin{maintheorem}
For non-symmetric instances with additive reward functions and additive costs, computing an optimal stable outcome is weakly NP-hard. \end{maintheorem}

The above result highlights the difficulty of the stable multi-principal model, in contrast to the classical single-agent, multi-action contract model, where computing an optimal contract with additive rewards is tractable.  %
We leave whether approximation algorithms exist in this setting as an intriguing question for future work. We then show polynomial time algorithms for two restricted families of additive reward functions. In the first, each principal benefits only when the agent works for that principal. In the second, which we call the \emph{weighted additive} setting, each principal \(i\) receives a fixed fraction \(w_i\) of the total reward generated by the selected subset \(S\). See Theorems~\ref{thm:nonsymmetric-setting1}, \ref{thm:weighted-additive-polytime}.

\subparagraph*{Organization} 
The remainder of the paper is organized as follows. After surveying the main related work, Section \ref{sec:prels} formally defines the stable multi-principal contract model. Sections \ref{sec:symmetric} and \ref{sec:nonsymmetric} study the symmetric and asymmetric principal settings, respectively, and Section \ref{sec:discussion} concludes with a discussion.

\subsection{Related Work} %

Contract theory studies how a principal can incentivize an agent to take costly actions that are not directly observable, with classical foundations in Holmstr\"om~\cite{holmstrom1979moral} and Grossman and Hart~\cite{grossman1983analysis}. 
Our work extends this basic principal-agent model to a setting with multiple strategic principals, each of whom offers a contract to the agent, while the agent chooses the group of principals it works for.
We restrict attention to linear contracts, a standard class of simple contracts whose power has been studied by D\"utting et al.~\cite{dutting2019simple}, and which are also supported by robustness considerations~\cite{carroll2015robustness}.
More broadly, our work belongs to algorithmic contract theory. See the survey of D\"utting et al~\cite{dutting2024algorithmic}.

\subparagraph*{Combinatorial contract design.}
D\"utting et al.~\cite{duetting2021combinatorial} introduced the combinatorial-action contract model, where a single agent chooses a subset of
costly actions. They gave a polynomial-time algorithm for gross substitutes rewards using the critical values approach, and showed NP-hardness for submodular rewards. 
Subsequent work extended the tractable frontier beyond gross substitutes, including supermodular rewards~\cite{dutting2024combinatorial,deo2024supermodular} and ultra valuations~\cite{feldman2025ultra}. 
The demand-types framework of Baldwin et al.~\cite{baldwin2026combinatorial} further unifies these results and gives tractability for additional classes, including GSC, GSC+, and the intersection of $\Delta$-substitutes and ASC. GSC was introduced by Sun and Yang~\cite{sun2006equilibria}. 
For submodular rewards, Ezra et al.~\cite{ezra2023approximability} studied approximation hardness, and related work studies the role of value and demand oracle access in obtaining approximation algorithms and query complexity barriers~\cite{dutting2024multi,dutting2024query}.

Another related algorithmic line studies multi-agent contracts, beginning with combinatorial agency \cite{babaioff2006combinatorial} and followed by multi-agent combinatorial contract models \cite{dutting2026multi,dutting2024multi}. These works capture combinatorial structure, but the contracting side is typically a single principal. In contrast, our model has several strategic principals and one agent.

\subparagraph*{Common agency and multi-principal contracts.}
Multi-principal contracting has been studied in economics under the framework of common agency, introduced by Bernheim and Whinston~\cite{bernheim1986common}.
Further work studies equilibrium structure, coordination, and richer multi-principal or multi-agent environments \cite{dixit1997common,prat2003games,laussel2001conflict,martimort2002revelation, marku2024robust} and in more applied domains~\cite{hu2019multi, saputra2020federated, saputra2020common}.

A related algorithmic line studies VCG-style contracts in common agency and principal-agent settings. Lavi and  Shamash~\cite{lavi2022principal} study VCG contracts whose transfers may depend on all principals' offers, and analyze their effect on the existence and efficiency of equilibrium outcomes. Alon et al.~\cite{alon2024incomplete} extend this perspective to incomplete information common agency settings, where principals have private values, and study when VCG-style contracts can guarantee truthfulness, welfare maximization, individual rationality, and limited liability.

Our work asks a different algorithmic question. We do not design a VCG-based contract schemes or allow a principal's payment rule to depend on the other principals'
offers. Instead, each principal independently chooses a simple linear contract.
The agent then chooses a subset of principals to work for, and we seek a company optimal outcome among those that are both implementable for the agent
and stable against unilateral deviations by the principals. Thus, the main difficulty in our model is not truthful implementation of a welfare-maximizing
outcome, but the computational interaction between combinatorial agent choice, company optimal outcome and equilibrium constraints among the principals.

\subparagraph*{Multi-leader single-follower Stackelberg games.}
Our model can also be viewed as a structured instance of a multi-leader single-follower Stackelberg game, where several leaders act simultaneously while anticipating the response of a common follower. The associated leader-follower Nash equilibrium similarly combines a best response by the follower with Nash-type stability among the leaders~\cite{hu2015multi}. Multi-leader extensions of Stackelberg games date back to Sherali~\cite{sherali1984multiple}. In general, these games exhibit difficult equilibrium-existence and computational issues~\cite{pang2005quasi,gan2018stackelberg}. In our setting, the leaders' decisions are restricted to one-dimensional linear contracts and the follower has a structured combinatorial response, which enables the algorithmic results developed in this paper. %

\subparagraph*{Concurrent complementary work.}
Anagnostides et al.~\cite{AnagnostidesBL+26} study how multiple agents can share a project in equilibrium while working for a single principal. We study the complementary problem of how multiple principals can share a project in equilibrium while incentivizing a single agent. Both papers are motivated by modern digital ecosystems, which facilitate economic sharing among multiple parties in a decentralized way.

% ===== Source: prelims.tex =====
\section{The Stable Multi-Principal Contract Problem}
\label{sec:prels}

A \emph{symmetric stable multi-principal contract setting} consists of a set of $n$ principals %
and a single common agent. 
The principals jointly incentivize the agent's efforts, with no centralized coordinator. To achieve this, each principal transfers to the agent a fraction of its reward from the agent's actions, and we require that these fractions form a stable equilibrium.

Formally, let \(P=[n]=\{1,\ldots,n\}\) be the principal set.
The agent chooses a subset \(S\subseteq [n]\) of principals to work for.\footnote{A more general version of the model separates the principal set from the agent's action set. Namely, for an action set \(E\), the agent may choose any subset \(S\subseteq E\), and the reward functions are defined over \(2^E\). Most of our results extend to this formulation.}
Each subset \(S\) has a cost \(c_S\ge 0\) for the agent, where costs are additive unless otherwise specified. %
We normalize \(c_{\emptyset}=0\).
In the symmetric setting, all principals share a common reward function $f:2^{[n]}\rightarrow \mathbb{R}_{\ge 0}$, where \(f(S)\) is the reward received by each principal when the agent chooses subset \(S\). We refer to this as the \emph{symmetric setting}; this means that all principals have the same reward function, and does not require \(f\) itself to be a symmetric set function. We normalize $f(\emptyset)=0$. We assume value oracle access to the reward and cost functions $f$ and $c$.\footnote{That is, we assume that for every subset $S\subseteq[n]$ we can access $f(S)$ and $c_S$ in $O(1)$ time.}
When explicitly stated, we also assume demand-oracle access to \(f\).\footnote{Given a price vector \(p\in\mathbb{R}_{\ge0}^n\), a demand oracle returns a set
\(
S\in\arg\max_{T\subseteq[n]}
\left\{f(T)-\sum_{j\in T}p_j\right\}.
\)}
The principals fund the agent by sharing a fraction of their rewards via linear contracts, where principal \(i\)'s contract is \(\alpha_i\in[0,1].\) We denote the contract vector by \(\veca=(\alpha_1,\ldots,\alpha_n).\) When the agent chooses subset \(S\), each principal \(i\) pays the agent \(\alpha_i f(S)\) and is left with \((1-\alpha_i) f(S).\)
Thus, the utilities of principal~$i$, the agent, and the principal collective are, respectively,
\begin{equation*}
    U_{i}(\veca,S):=(1-\alpha_i)f(S);~~~
    U_A(\veca,S):=\left(\sum_{i\in P}\alpha_i f(S)\right)-c_S;~~~
    U_C(\veca,S):=\sum_{i\in P} U_i(\veca,S).
\end{equation*}

Writing $A=\sum_{i\in P}\alpha_i$ for the \textit{total contract level}, in the symmetric setting these simplify to
\[
U_A(\veca,S)=Af(S)-c_S;~~~
U_C(\veca,S)=(n-A)f(S).
\]
The interaction proceeds as follows. First, the principals simultaneously choose their contracts. The agent observes the full contract vector \(\veca\) and then chooses a subset \(S\subseteq [n]\) maximizing its utility. Rewards are then realized and the corresponding payments are made.

\subparagraph*{Agent's best response}
We say a contract vector $\veca$ \emph{implements} (or incentivizes) a subset~\(S\) if the agent weakly prefers \(S\) to every other subset $T\subseteq [n]$. That is, $U_A(\veca,S)\ge U_A(\veca,T)$.
In this case we say $S$ is the agent's \emph{best response}.
In particular, the comparison with the empty set \(T=\emptyset\) implies $U_A(\veca,S) \ge 0$ for every implemented subset, since $U_A(\veca,T)=\sum_{i\in P}\alpha_i f(\emptyset)-c_{\emptyset}$ where \(f(\emptyset)=0\) and \(c_{\emptyset}=0\). 
Therefore, the agent's participation constraint (a.k.a.~individual rationality) by which participation leads to no loss is already included in the implementation condition.
We do not impose a tie-breaking rule among the agent's best responses. Thus, if several subsets maximize the agent's utility, each of them is implementable, and the implemented subset \(S\) is part of the outcome. Our equilibrium notion below is robust to this multiplicity of best responses.

\subparagraph*{Principals' equilibrium}
A pair \((\veca,S)\) satisfies the principals' equilibrium condition if no principal $i$ can improve its utility $U_i(\veca,S)$ by changing only $\alpha_i$, taking into account the updated best response of the agent. We use a robust no-deviation requirement: after a unilateral deviation, the deviating principal must not benefit from \emph{any} subset that is a best response, i.e., maximizes the agent's utility after the deviation. %

Formally, suppose that principal \(j\) replaces contract \(\alpha_j\) with \(\alpha_j'\), while all other principals keep their contracts $\veca_{-j}$ fixed. Let $\veca'=(\alpha'_j,\veca_{-j})$.
Let \(S'\subseteq [n]\) be a subset maximizing the agent's utility after the deviation, i.e., $U_A(\veca',S')\ge U_A(\veca',T)$ for every subset $T\subseteq[n]$.
As the deviation should not be profitable for principal \(j\), we
require that $U_j(\veca,S)\ge U_j(\veca',S')$.
This must hold for every principal \(j\in P\), every valid deviation \(\alpha_j'\in[0,1]\), and every subset \(S'\subseteq P\) that maximizes the agent's utility after the deviation.

\subparagraph*{Non-symmetric extension}
We also consider a \emph{non-symmetric} extension of the model, studied in Section~\ref{sec:nonsymmetric}, in which each principal \(i\in P\) has an individual reward function \( f_i:2^{[n]}\rightarrow\mathbb{R}_{\ge 0}, \) with \(f_i(\emptyset)=0\). In this case, the utilities are
\begin{equation*}
    U_{i}(\veca,S):=(1-\alpha_i)f_i(S);~~~
    U_A(\veca,S):=\left(\sum_{i\in P}\alpha_i f_i(S)\right)-c_S;~~~
    U_C(\veca,S):=\sum_{i\in P} U_i(\veca,S).
\end{equation*}

The definitions of implementation and principals' equilibrium extend unchanged to this setting.

\subparagraph*{Stable outcomes and our objective}
In either setting, a pair \((\veca,S)\) is called a {\em stable outcome} if \(\veca\) implements~\(S\), and the principals' equilibrium condition holds.
Our goal is %
to compute, among all stable outcomes, one that maximizes the collective utility of the principals. The computational problem studied in this paper is thus: given value access to the reward function $f$ (or the reward functions \(f_1,\ldots,f_n\) in the non-symmetric setting) and the cost function \(c\), find a stable outcome \((\veca,S)\) maximizing \(U_C(\veca,S)\), or decide that no stable outcome exists.

Stable outcomes do not always exist, even in simple non-symmetric instances. The following proposition formalizes this observation.

\begin{proposition}
\label{prop:no-stable-outcome}
Stable outcomes need not exist even in simple non-symmetric instances. In particular, non-existence can arise:
\begin{enumerate}
    \item with additive costs and submodular reward functions, and
    \item with additive reward functions and a monotone cost function.
\end{enumerate}
\end{proposition}

\begin{proof}
We prove the two statements by construction.

\subparagraph*{Additive costs and submodular rewards.}

Let $n=2$. Consider a two-principal contract setting with additive costs and submodular reward functions, as follows:
\[
\begin{array}{c|ccc}
S & f_1(S) & f_2(S) & c_S\\
\hline
\emptyset & 0 & 0 & 0\\
\{1\} & 1 & 2 & \frac23\\
\{2\} & 2 & 1 & \frac23\\
\{1,2\} & 2 & 2 & \frac43
\end{array}
\]

\subparagraph*{Analysis.}
Denote the contract vector by $(a,b)\in[0,1]^2$. The agent's utilities are
\[
\begin{aligned}
U_A((a,b),\emptyset)&=0,\quad
U_A((a,b),\{1\})=a+2b-\frac23,\\
U_A((a,b),\{2\})&=2a+b-\frac23,\quad
U_A((a,b),\{1,2\})=2a+2b-\frac43.
\end{aligned}
\]
In particular,
\[
U_A(\{2\})-U_A(\{1\})=a-b,\quad
U_A(\{1,2\})-U_A(\{1\})=a-\frac23,\quad
U_A(\{1,2\})-U_A(\{2\})=b-\frac23.
\]
We consider all possible implemented subsets.
\begin{itemize}
    \item Suppose $\emptyset$ is implemented. Then \( a+2b\le\frac23,\quad 2a+b\le\frac23 \)
    and since $a,b \ge 0$ we get $a,b\le\frac13$. Principal~1 can increase its contract to
    \(a'=\max\left\{b,\frac{\frac23-b}{2}\right\}+\eps\)
     (note that since $b\le\frac13$, for sufficiently small $\eps>0$ it holds $a' < 1$). Then
    \[
    \begin{gathered}
    U_A((a',b),\{2\})>0,\\
    U_A((a',b),\{2\})-U_A((a',b),\{1\})=a'-b>0,\\
    U_A((a',b),\{2\})-U_A((a',b),\{1,2\}) =\frac23-b>0.
    \end{gathered}
    \]
    Hence $\{2\}$ becomes the unique best response. Principal~1 improves its utility from $0$ to
    \(U_1((a',b),\{2\})=2(1-a')>0\) (for small enough $\eps$).

    \item Suppose $\{1\}$ is implemented. Then from agent implementation:
    \(a+2b\ge\frac23,~~ b\ge a,~~ a\le\frac23.\)
    Next we divide into cases:
    \begin{itemize}
        \item If $b=a=\frac23$: principal~2 can decrease its contract to $b'=0$. 
        Then \(U_A(\{1\})=0, U_A(\{2\})=\frac23, U_A(\{1,2\})=0\), so $\{2\}$ is the unique best response. 
        Principal~2's utility therefore increases from
        \((1-\frac23)2=\frac23\) to $(1-0)1=1$.
         
        \item If $b=a$, $a<\frac23$: principal~1 can increase its contract to $a'=a+\varepsilon$, where $0<\varepsilon<(1-a)/2$. Remember since $\{1\}$ was implemented $a+2b-\frac23 \ge0$, so $3a \ge \frac23$. Then
        \[
        \begin{aligned}
        U_A((a',b),\{2\})=3a+2\eps-\frac23>0,\\
        U_A((a',b),\{2\})-U_A((a',b),\{1\})=a'-b>0,\\
        U_A((a',b),\{2\})-U_A((a',b),\{1,2\}) =\frac23-b>0.
        \end{aligned}
        \]
        Hence \(\{2\}\) is the unique best response. Principal~1's utility therefore increases from
        \(1(1-a)\) to $2(1-a-\varepsilon)>1-a.$
    
        \item  If $b>a$ and $a+2b>\frac23$, principal~2 can decrease its contract to $b'=b-\eps$, where
        \(
        0<\eps<\min\left\{b-a,\frac{a+2b-\frac23}{2}\right\}.
        \)
        The inequalities defining $\{1\}$ as a best response are preserved, while
        principal~2's utility increases from $2(1-b)$ to
        \( 2(1-b+\varepsilon)>2(1-b).\)

        \item If $b>a$ and $a+2b=\frac23$. Principal~1 sets
        $a'=b+\varepsilon$ for sufficiently small $\varepsilon>0$. Then $\{2\}$
        is the unique best response, since
        \[
        U_A(\{2\}) = 3b+2\eps-\frac23 > 0, 
        U_A(\{2\})-U_A(\{1\})=\eps>0,
        U_A(\{2\})-U_A(\{1,2\})=\frac23-b>0.
        \]
        The above uses that  $3b > \frac23$ since $b>a, a=\frac23-2b$, and $b\le \frac13$, due to $a+2b=\frac23$ and $a\ge0$.
        Principal~1's gain is
        \(
        2(1-b-\eps)-1(1-a)
        =\frac53-4b-2\eps
        \ge\frac13-2\eps>0
        \)
        for sufficiently small $\eps$.
    \end{itemize}

    \item The case in which $\{2\}$ is implemented is symmetric, after exchanging principals~1 and~2.

    \item Finally, suppose $\{1,2\}$ is implemented. Then  \(a\ge\frac23, b\ge\frac23.\)
    If $a>\frac23$, principal~1 can decrease its contract to  $a'=a-\eps$ for any $0<\eps<a-\frac23$, preserving
    $\{1,2\}$ as a best response and increasing its utility from $2(1-a)$ to $2(1-a+\eps)$. By symmetry, if $b>\frac23$, principal~2 has the  analogous deviation.

    It remains only to consider \((a,b)=\left(\frac23,\frac23\right).\)
    If $\{1,2\}$ is selected, principal~2 can deviate to $b'=0$. The agent's utilities then become
    \[
    U_A(\{1\})=0,
    U_A(\{2\})=\frac23,
    U_A(\{1,2\})=0,
    \]
    so $\{2\}$ is uniquely implemented. Principal~2's utility increases from $\left(1-\frac23\right)f_2(\{1,2\})=\frac23$
    to $(1-0)f_2(\{2\})=1.$
    \end{itemize}

Thus, this instance has no stable outcome.

\subparagraph*{Additive rewards and a monotone cost function.}
Let $n=2$. Consider a two-principal contract setting with additive reward functions and a monotone cost function, as follows:
\[
\begin{array}{c|ccc}
S & f_1(S) & f_2(S) & c_S\\
\hline
\emptyset & 0 & 0 & 0\\
\{1\} & 2 & 1 & 0\\
\{2\} & 1 & 2 & 0\\
\{1,2\} & 3 & 3 & 7
\end{array}
\]
\subparagraph*{Analysis.} Denote the contract vector by $(a,b)\in[0,1]^2$.
The agent never chooses $\{1,2\}$ since even if $a=b=1$, the agent's utility is $U_A((a,b),\{1,2\})=f_1(\{1,2\})+f_2(\{1,2\})-c_{\{1,2\}}<0$. The agent's utilities for the singletons are $U_A((a,b),\{1\})=af_1(\{1\})+bf_2(\{1\})=2a+b$ and $U_A((a,b),\{2\})=af_1(\{2\})+bf_2(\{2\})=a+2b$. The agent thus strictly prefers $\{1\}$ over both $\{2\}$ and $\emptyset$ when $a>b$, and similarly the agent strictly prefers $\{2\}$ when $b>a$. However, if $a>b$, then principal~1 can decrease its contract $a$ by any $\varepsilon<a-b$, preserving the best response of $\{1\}$ while strictly increasing its utility $U_1$. By symmetry, $b>a$ is also unstable. Three cases remain:
\begin{itemize}
    \item $0\le a=b<1$ and a singleton is selected. Without loss of generality assume $\{1\}$ is selected. Then principal~2 can increase its contract by any $\varepsilon<(1-a)/2$, causing the agent to strictly prefer $\{2\}$, while improving its own utility: $U_2((a,a+\varepsilon),\{2\})=2(1-a-\varepsilon)>2(1-a)-(1-a)=U_2((a,a),\{1\})$. 
    \item $a=b=0$ and $\emptyset$ is selected. Then either one of the principals can increase its contract by any $\varepsilon\in(0,1)$, causing the agent to strictly prefer a singleton, while improving its own utility from zero to positive.
    \item $a=b=1$ and a singleton is selected. Without loss of generality assume $\{1\}$ is selected. Then principal~2 can decrease its contract by any $\varepsilon\in(0,1)$, preserving the selected singleton as the single best response, while improving its own utility from zero to positive.
\end{itemize}
Thus, this instance also has no stable outcome, completing the proof.

\end{proof}

% ===== Source: symmetric.tex =====
\section{Symmetric Reward Functions}
\label{sec:symmetric}

In this section we study the symmetric setting, where all principals share the same reward function \(f:2^P\to\mathbb{R}_{\ge 0}\), i.e., \(f_i(S)=f(S)\) for every \(i\in P\) and \(S\subseteq P\).

As observed in Section~\ref{sec:prels}, in this setting the agent's incentives and the company utility depend on the contract vector only through the total contract level \(A=\sum_{i\in P}\alpha_i\).
The principals' equilibrium constraints, however, still depend on the individual contracts: if principal \(j\) changes its contract from \(\alpha_j\) to \(\alpha'_j\), then the new total contract level is \(A'=A-\alpha_j+\alpha'_j\), while the deviating principal's utility depends on the individual contract \(\alpha'_j\). This distinction is the main technical difficulty in the symmetric setting.

\subsection{Equal-Share Lemma}

The following lemma is the first use of a recurring technique in the paper, which we call \emph{deviation transfer}. In the symmetric setting, it implies that the individual contracts can be averaged without losing stability or changing the relevant utilities. This is not a standard averaging argument: averaging clearly preserves the agent's implementation constraints, but it is not immediate that it also preserves the principals'  equilibrium constraints. Later, in the weighted non-symmetric setting, we use a related deviation-transfer argument to prove that the feasible contract values of each principal form a single interval. Thus, the lemma below is not only a simplification of the symmetric case, but also the basic structural idea behind our later algorithms.

\begin{lemma}[Equal-share lemma]
\label{lem:equal-share}
In the symmetric setting with an arbitrary cost function, for every stable outcome \((\veca,S)\), there exists a stable outcome \((\bar{\veca},S)\) in which all principals offer the same contract,
\(\bar{\alpha}_i=A/n\), \(\forall i\in P\), where \(A=\sum_{i\in P}\alpha_i\). Moreover, \((\bar{\veca},S)\) has the same agent utility and the same company utility as \((\veca,S)\).
\end{lemma}

\begin{proof}
Let \((\veca,S)\) be a stable outcome, and let \(A=\sum_{i\in P}\alpha_i\). Define the symmetric contract \(\bar{\alpha}_i=\bar{\alpha}=A/n\) for every \(i\in P\).

First, \(S\) is still implemented under \(\bar{\veca}\). Indeed, in the symmetric setting the agent's utility from a subset \(T\) depends on the contract vector only through the total contract level: $U_A(\veca,T)=Af(T)-c_T$.
Since \(\veca\) and \(\bar{\veca}\) have the same total level \(A\), they induce the same set of agent best responses. Therefore \(S\) is implemented by \(\bar{\veca}\).

Next to prove is principals' equilibrium. Consider a unilateral deviation from the symmetric contract, where one principal changes its contract from \(\bar{\alpha}\) to some \(\bar{\alpha}'\in[0,1]\). Let $A'=A-\bar{\alpha}+\bar{\alpha}'$ be the new total contract level, and let \(S'\) be any subset implemented after this deviation. Note that if \(A'=A\), then \(\bar{\alpha}'=\bar{\alpha}\), and \(S'\) is also implemented under the original contract \(\veca\). If \(f(S')>f(S)\), then any principal \(i\) with \(\alpha_i<1\) would violate stability by taking \(\alpha_i'=\alpha_i\). If no such principal exists, then \(\bar{\alpha}=1\) and the desired inequality is trivial. Thus
\(
(1-\bar{\alpha})f(S)\ge (1-\bar{\alpha}')f(S').
\)

Assume first that \(A'>A\). Let \(i_{\min}\in\arg\min_i\alpha_i\), and write \(\alpha_{\min}=\alpha_{i_{\min}}\). Since \(\alpha_{\min}\le\bar{\alpha}\), define \( \alpha'_{\min}=\alpha_{\min}+(\bar{\alpha}'-\bar{\alpha}). \) 

This is a valid deviation from the original contract: since \(\bar{\alpha}'\ge\bar{\alpha}\) and $\alpha_{\min}\ge 0$, we have \(\alpha'_{\min}\ge0\), and since \(\alpha_{\min}\le\bar{\alpha}\), we have \(\alpha'_{\min}\le\bar{\alpha}'\le1\), so \(\alpha'_{\min}\in [0,1]\). Moreover, replacing \(\alpha_{\min}\) by \(\alpha'_{\min}\) changes the total contract level from \(A\) to \(A'\), so the same subset \(S'\) is implementable after this deviation from the original contract. 

Since \((\veca,S)\) is stable, \( (1-\alpha_{\min})f(S)\ge (1-\alpha'_{\min})f(S'). \)

Let \(\Delta=\bar{\alpha}-\alpha_{\min}=\bar{\alpha}'-\alpha'_{\min}\ge0\). 

Rewriting the last inequality gives \( (1-\bar{\alpha})f(S) \ge (1-\bar{\alpha}')f(S')+\Delta\bigl(f(S')-f(S)\bigr). \) 

Since \(S\) is implemented at total level \(A\) and \(S'\) is implemented at total level \(A'\), we have \(Af(S)-c_S\ge Af(S')-c_{S'}\) and \(A'f(S')-c_{S'}\ge A'f(S)-c_S\). Adding the two inequalities gives \((A'-A)(f(S')-f(S))\ge0\). 
Because \(A'>A\), this implies \(f(S')\ge f(S)\). 
Therefore \(\Delta(f(S')-f(S))\ge0\), and hence \( (1-\bar{\alpha})f(S)\ge(1-\bar{\alpha}')f(S'). \)
Thus the deviation from the symmetric contract is not profitable. 

Now assume \(A'<A\). Let \(i_{\max}\in\arg\max_i\alpha_i\), and write \(\alpha_{\max}=\alpha_{i_{\max}}\). Since \(\alpha_{\max}\ge\bar{\alpha}\), define \( \alpha'_{\max}=\alpha_{\max}+(\bar{\alpha}'-\bar{\alpha}). \) 

This is a valid deviation from the original contract: since \(\bar{\alpha}'\le\bar{\alpha}\), we have \(\alpha'_{\max}\le\alpha_{\max}\le1\), and since \(\alpha_{\max}\ge\bar{\alpha}\), we have \(\alpha'_{\max}\ge\bar{\alpha}'\ge0\), so \(\alpha'_{\max} \in [0,1]\). 
Moreover, replacing \(\alpha_{\max}\) by \(\alpha'_{\max}\) changes the total contract level from \(A\) to \(A'\), so the same subset \(S'\) is implementable after this deviation from the original contract.

Since \((\veca,S)\) is stable, \( (1-\alpha_{\max})f(S)\ge (1-\alpha'_{\max})f(S'). \)

Let \(\Delta=\alpha_{\max}-\bar{\alpha}=\alpha'_{\max}-\bar{\alpha}'\ge0\). 

Rewriting the last inequality gives \( (1-\bar{\alpha})f(S) \ge (1-\bar{\alpha}')f(S')+\Delta\bigl(f(S)-f(S')\bigr). \)

As above, the agent optimality inequalities at \(A\) and \(A'\) imply \((A'-A)(f(S')-f(S))\ge0\). Since now \(A'<A\), we get \(f(S')\le f(S)\). Therefore \(\Delta(f(S)-f(S'))\ge0\), and again \( (1-\bar{\alpha})f(S)\ge(1-\bar{\alpha}')f(S'). \) 
Thus no unilateral deviation from the symmetric contract is profitable. 

Finally, the agent and company utilities are preserved because they depend only on the total contract level \(A\). 
The agent utility is \(U_A(\veca,S)=Af(S)-c_S=U_A(\bar{\veca},S)\), and the company utility is \( U_C(\veca,S) = \sum_{i\in P}(1-\alpha_i)f(S) = (n-A)f(S) = U_C(\bar{\veca},S). \)

Therefore \((\bar{\veca},S)\) is stable and has the same agent utility and company utility as \((\veca,S)\). \end{proof}

Thus, for the remainder of this section, we consider only symmetric contracts and write $\alpha_i=\alpha$ for all $i\in P$. We identify each such contract with its total contract level $A=n\alpha$.

\subsection{Equilibrium Filtering over Demand Regions}

For a total contract level \(A\), the agent chooses a subset maximizing \(Af(S)-c_S\). For a subset \(S\subseteq P\), define its \textit{demand region} as
\[
I(S)=\{A\in[0,n]: Af(S)-c_S\ge Af(T)-c_T \text{ for every }T\subseteq P\}.
\]
Equivalently, \(I(S)\) is the set of total contract levels at which the agent can be incentivized to choose \(S\). Since \(I(S)\) is an intersection of linear inequalities in \(A\), it is an interval, possibly empty.

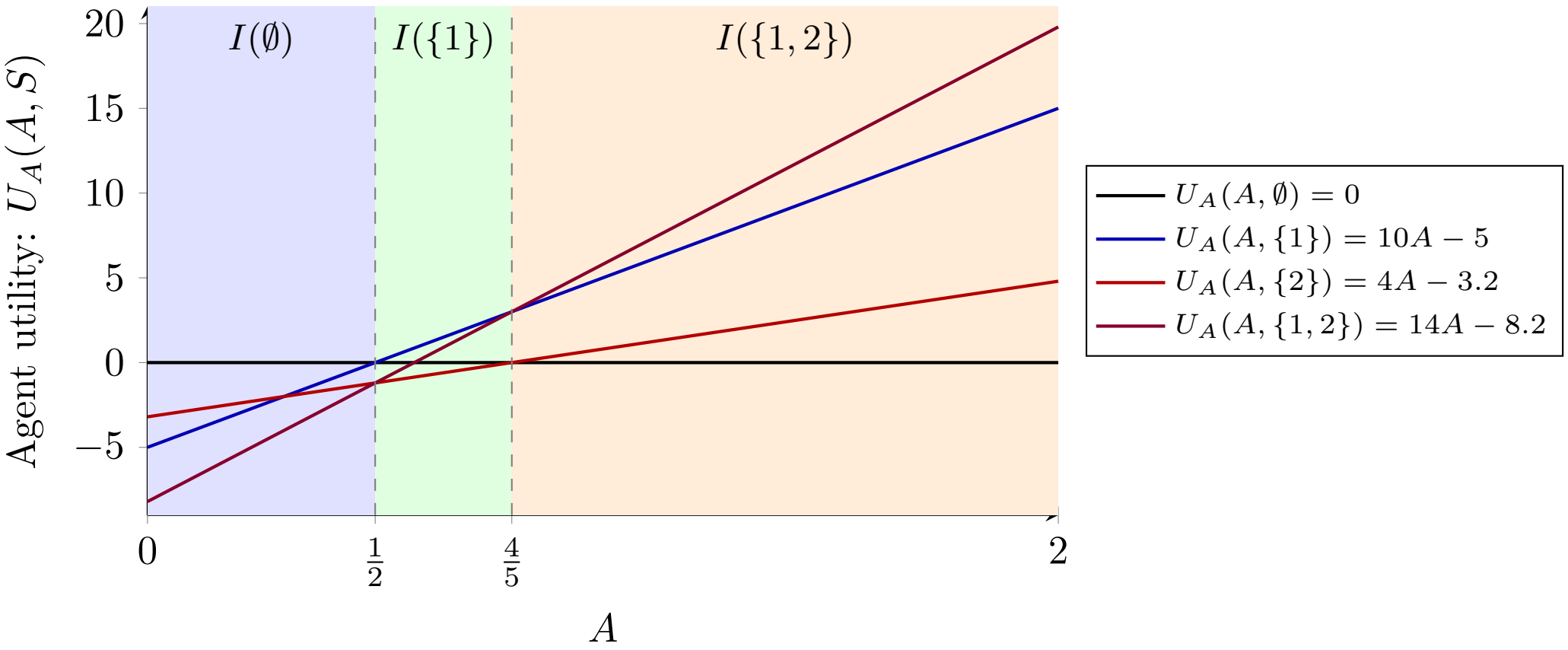
\begin{figure}[tbp]
\centering
\begin{tikzpicture}
\begin{axis}[
    width=9.5cm,
    height=6cm,
    xmin=0, xmax=2,
    ymin=-9, ymax=21,
    axis lines=left,
    xlabel={$A$},
    ylabel={Agent utility: $U_A(A,S)$},
    xtick={0,0.5,0.8,2},
    xticklabels={$0$,$\frac12$,$\frac45$,$2$},
    ytick={-5,0,5,10,15,20},
    legend style={
        at={(1.03,0.5)},
        anchor=west,
        font=\scriptsize,
        fill=white,
        draw=black,
        cells={anchor=west},
        inner sep=2pt
    },
    clip=false
]

\fill[blue!12]
    (axis cs:0,-9) rectangle (axis cs:0.5,21);

\fill[green!12]
    (axis cs:0.5,-9) rectangle (axis cs:0.8,21);

\fill[orange!15]
    (axis cs:0.8,-9) rectangle (axis cs:2,21);

\addplot[thick,black,domain=0:2] {0};
\addlegendentry{$U_A(A,\emptyset)=0$}

\addplot[thick,blue!70!black,domain=0:2] {10*x-5};
\addlegendentry{$U_A(A,\{1\})=10A-5$}

\addplot[thick,red!70!black,domain=0:2] {4*x-3.2};
\addlegendentry{$U_A(A,\{2\})=4A-3.2$}

\addplot[thick,purple!70!black,domain=0:2] {14*x-8.2};
\addlegendentry{$U_A(A,\{1,2\})=14A-8.2$}

\addplot[dashed,gray]
    coordinates {(0.5,-9) (0.5,21)};

\addplot[dashed,gray]
    coordinates {(0.8,-9) (0.8,21)};

\node[font=\small] at (axis cs:0.25,19)
    {$I(\emptyset)$};

\node[font=\small] at (axis cs:0.65,19)
    {$I(\{1\})$};

\node[font=\small] at (axis cs:1.4,19)
    {$I(\{1,2\})$};

\node[font=\small,anchor=south]
    at (axis cs:0.5,21)
    {};

\node[font=\small,anchor=south]
    at (axis cs:0.8,21)
    {};

\end{axis}
\end{tikzpicture}
\caption{
Demand regions in a symmetric additive instance with two principals, with rewards $f(\{1\})=10$, $f(\{2\})=4$ and costs $c_{\{1\}}=5$, $c_{\{2\}}=3.2$. The curves show the agent's utility $Af(S)-c_S$ as a function of the total contract level $A$. The critical values $A=\frac{1}{2}$ and $A=\frac{4}{5}$ determine the demand regions $I(\emptyset)=[0,\frac{1}{2}]$, $I(\{1\})=[\frac{1}{2},\frac{4}{5}]$, and
$I(\{1,2\})=[\frac{4}{5},2]$, while $I(\{2\})=\emptyset$.
}
\label{fig:demand-regions-example}
\end{figure}

Figure~\ref{fig:demand-regions-example} illustrates the demand regions, using the simple example from Section~\ref{sec:intro} (Example~\ref{ex:example_SAMA}).

The endpoints of nonempty demand regions are the critical points of the agent's demand. Between two consecutive critical points, the set of implementable subsets does not change. At a critical point, several subsets may be implementable. 
However, for both company-utility maximization and the equilibrium test, it suffices to consider a best response with maximum reward $f(S)$. For a fixed total contract level $A$, such a best response maximizes the company utility $(n-A)f(S)$ and every principal's current utility. Likewise, following any fixed unilateral deviation, the deviating principal's utility is maximized among the agent's best responses by one with maximum reward $f(S)$.  

Assume that the maximum-reward demand regions can be enumerated as \linebreak[4] \(\mathcal R=\allowbreak\{(L_q,R_q,S_q)\}_{q=1}^m\), where, for every $A\in[L_q,R_q)$, $S_q$ is an agent best response with maximum reward $f(S)$ among all best responses at $A$. Thus, the intervals $[L_q,R_q)$ partition $[0,n)$, and
$\mathcal R$ contains a maximum-reward best response at every relevant total
contract level.%

The demand regions capture how the agent's response varies with the total contract level. 

\begin{theorem}
\label{thm:critical-regions}
In the symmetric setting with an arbitrary cost function, if the maximum-reward demand regions can be enumerated and evaluated in polynomial time, then there exists a polynomial time algorithm that computes an optimal stable outcome or determines that no stable outcome exists.
\end{theorem}

\begin{algorithm}[tbp]
\caption{Symmetric Equilibrium-Filtering Algorithm}
\label{alg:symmetric-critical-regions}
\begin{algorithmic}[1]
\Require Maximum-reward demand regions \(\mathcal R=\{(L_q,R_q,S_q)\}_{q=1}^m\)
\Ensure An optimal stable outcome \((\veca,S)\), or \textsc{No Stable Outcome}

\State \(\mathcal E\gets \{0,n\}\cup\{L_q:(L_q,R_q,S_q)\in\mathcal R\}\)
\State Initialize an empty candidate list \(\mathcal C\)

\For{each \(A\in\mathcal E\)}
    \State Choose
    \(S(A)\in \arg\max\{f(S_q): (L_q,R_q,S_q)\in\mathcal R,\ A\in[L_q,R_q]\}\)
    \State \(U(A)\gets (n-A)f(S(A))\)
    \State Add \((A,S(A),U(A))\) to \(\mathcal C\)
\EndFor

\State Sort \(\mathcal C\) in non-increasing order of \(U\)

\For{each candidate \((A,S,U)\in\mathcal C\)}
    \State \(\alpha\gets A/n\)
    \State \(\textsc{Stable}\gets \textbf{true}\)

    \For{each maximum reward demand region \((L_q,R_q,S_q)\in\mathcal R\)}
        \State \(\alpha'_q\gets \max\{0,\;L_q-(n-1)\alpha\}\)
        \State \(A'_q\gets (n-1)\alpha+\alpha'_q\)

        \If{\(\alpha'_q\le 1\) and \(A'_q\in[L_q,R_q]\)}
            \If{\((1-\alpha'_q)f(S_q)>(1-\alpha)f(S)\)}
                \State \(\textsc{Stable}\gets \textbf{false}\)
                \State \textbf{break}
            \EndIf
        \EndIf
    \EndFor

    \If{\(\textsc{Stable}\)}
        \State \Return \((\veca,S)\)
    \EndIf
\EndFor

\State \Return \textsc{No Stable Outcome}
\end{algorithmic}
\end{algorithm}

\begin{proof}
By the Equal Share Lemma, it suffices to consider symmetric contracts.
We therefore write \(\alpha_i=\alpha\) for every \(i\in P\), and identify a contract with its total contract level \(A=n\alpha\).

First, we show that it suffices to consider the candidate levels used by Algorithm~\ref{alg:symmetric-critical-regions}. Let \((\veca,S)\) be a stable symmetric outcome, and let \(A=n\alpha\). If \(A\in\{0,n\}\), then \(A\) is included in \(\mathcal E\). Assume therefore that \(0<A<n\). If \(A\) is not the left endpoint of \(I(S)\), then there exists \(\eps>0\) such that \(A-\eps\in I(S)\) and \(\eps\le \alpha\). Consider a unilateral deviation in which one principal decreases its contract from \(\alpha\) to \(\alpha-\eps\).
The new total contract level is \(A-\eps\), so \(S\) is still implemented. The deviating principal's utility increases from \((1-\alpha)f(S)\) to \((1-\alpha+\eps)f(S)\), contradicting stability whenever \(f(S)>0\). If \(f(S)=0\), then the zero contract is stable, with the same company utility. %
Moreover, stability implies that \(S\) has maximum reward among all best responses at \(A\), so \(A\) is also the left endpoint of a maximum-reward demand region.
Hence, if a stable outcome exists, there is a stable outcome at a candidate value considered by the algorithm.

At a candidate value \(A\), several subsets may be implementable. The algorithm chooses a subset \(S(A)\) with maximum reward among all implementable subsets at \(A\). This is without loss. Indeed, replacing an implementable subset by one with larger reward preserves the agent's implementation constraint and only increases the company utility \((n-A)f(S)\). Also, it only increases the current utility \((1-\alpha)f(S)\) of every principal, while the set of possible deviations remains unchanged. Thus, if some implementable subset at \(A\) can be part of a stable outcome, then the maximum-reward implementable subset at \(A\) can also be used.

We now prove that the stability check performed by the algorithm is correct.
Fix a candidate \((A,S)\), and let \(\alpha=A/n\). Suppose that a principal deviates to some valid contract \(\alpha'\in[0,1]\). Since the other \(n-1\) principals keep offering \(\alpha\), the new total contract level is
\(
A'=(n-1)\alpha+\alpha'.
\)
Let \(T\) be a subset implemented after this deviation. (If \(A'=n\), then \(\alpha'=1\), so the deviating principal's utility is \(0\) and the deviation cannot be profitable.) Otherwise, let \((L_q,R_q,S_q)\in\mathcal R\) be the maximum-reward demand region containing \(A'\). Then \(f(T)\le f(S_q)\), and hence the deviating principal's utility is at most \((1-\alpha')f(S_q) \). For all deviations reaching this same maximum-reward demand region, this quantity is maximized by the smallest valid \(\alpha'\) that reaches the region.
The smallest such value is
\[
\alpha'_q=\max\{0,L_q-(n-1)\alpha\}.
\]
The corresponding total contract level is \(A'_q=(n-1)\alpha+\alpha'_q\). If \(\alpha'_q\le 1\) and \(A'_q\in[L_q,R_q]\), then \(\alpha'_q\) is the best possible deviation to this maximum-reward demand region. %
Therefore, if
\[
(1-\alpha'_q)f(S_q)\le (1-\alpha)f(S),
\]
then no deviation to this maximum-reward %
demand region is profitable. If either \(\alpha'_q>1\) or \(A'_q\notin[L_q,R_q]\), then no valid deviation reaches this region.

It follows that checking the representative deviation \(\alpha'_q\) for every maximum-reward demand region %
covers all possible valid unilateral deviations. Hence, if the algorithm accepts a candidate \((A,S)\), then no principal has a profitable valid unilateral deviation, so \((\veca,S)\) is stable.

Conversely, if a candidate \((A,S)\) is not stable, then there exists a principal, a valid deviation \(\alpha'\), and a subset \(T\) implemented after the deviation, such that
\[ (1-\alpha')f(T)>(1-\alpha)f(S).\]
Let \(A'=(n-1)\alpha+\alpha'\). Since the deviation is profitable, \(A'<n\). Let \((L_q,R_q,S_q)\in\mathcal R\) be the maximum-reward demand region containing \(A'\). Then \(f(S_q)\ge f(T)\). By the previous argument, the
representative deviation \(\alpha'_q\) checked by the algorithm satisfies \(\alpha'_q\le\alpha'\). Therefore,
\[
(1-\alpha'_q)f(S_q)
\ge (1-\alpha')f(T)
> (1-\alpha)f(S).
\]
Therefore, the algorithm rejects this candidate.

The algorithm scans the candidates in non-increasing order of company utility. 
By the candidate-completeness argument above, every relevant stable outcome is represented by some candidate in \(\mathcal C\), and by the stability-check argument, the algorithm accepts exactly the stable candidates. Therefore, the first accepted candidate is an optimal stable outcome. If no candidate is accepted, then no stable outcome exists.

Finally, if \(m=|\mathcal R|\), then \(|\mathcal C|=O(m)\). For each candidate, the algorithm checks all \(m\) demand regions. Thus, after the demand regions are enumerated and evaluated, the filtering time is \(O(m^2)\).
\end{proof}

\subsection{Reward Function Classes with Polynomially-Many Demand Regions}
\label{subsec:poly-demand-regions}

We now apply the filtering theorem to reward function classes for which the classical single principal combinatorial contract problem admits polynomially many critical values and efficient demand queries. 
In our symmetric setting, the agent's best response at total contract level \(A\) is exactly the same demand problem as in the classical model with linear contract parameter \(A\). 
Hence, the critical-value framework from classical combinatorial contracts can give the maximum-reward demand region representation required by Theorem~\ref{thm:critical-regions}. Indeed, once two consecutive critical values are known, a demand query at any point strictly between them returns a best response that is also a maximum-reward best response at the left critical value~\cite{duetting2021combinatorial}.
Our additional contribution is the equilibrium filter: after the demand regions are generated, we check stability against unilateral deviations of the principals in polynomial time.
We can therefore combine these single principal candidate generation results with Theorem~\ref{thm:critical-regions}. The classical results provide polynomially many critical values and allow them to be enumerated using demand queries. Querying between consecutive critical values then gives the maximum-reward demand regions required by Theorem~\ref{thm:critical-regions}.
The theorem then performs the additional multi principal equilibrium check.

\begin{corollary}
\label{cor:tractable-symmetric-classes}
In the symmetric setting, the following is a sufficient condition for the existence of a polynomial time algorithm that computes an optimal stable outcome or determines that no stable outcome exists: The reward and cost functions belong to classes for which the corresponding single-principal combinatorial-action problem admits polynomially-many critical values, as well as polynomial time %
implementation of demand queries. 
\end{corollary}

In particular, by \cite{baldwin2026combinatorial} this holds for gross substitutes, supermodular rewards, ultra valuations, GSC, GSC+, and the intersection of \(\Delta\)-substitutes and ASC.

\begin{proof} %
For each of the stated classes, the corresponding single principal results provide polynomially many critical values and polynomial time demand queries. As shown in Section~\ref{subsec:poly-demand-regions}, these allow us to construct in polynomial time the maximum-reward demand regions required by
Theorem~\ref{thm:critical-regions}. 
Applying the equilibrium filtering algorithm of Theorem~\ref{thm:critical-regions} to these regions checks that valid profitable unilateral deviations of the principals do not exist, and returns the best stable candidate or determines that no stable outcome exists, in polynomial time. %
\end{proof}

\subsection{Hardness for Submodular Rewards}
\label{subsec:symmetric-submodular-inapprox}
The previous sections give polynomial-time algorithms for reward classes whose maximum-reward demand regions can be efficiently enumerated. We now show that this positive result does not extend to general submodular rewards: even obtaining a \(1/3\)-approximation to the optimal stable company utility is NP-hard.
Before turning to approximation hardness, we note that standard discretization arguments from classical combinatorial contracts do not directly extend to our setting, since stability may be violated by non-local deviations that skip intermediate demand regions. Example~\ref{ex:nonlocal-deviation-example} gives a simple additive example illustrating this phenomenon.

\begin{example}[Non-Local Deviations]
\label{ex:nonlocal-deviation-example}
Consider a symmetric additive instance with three principals, rewards \(r=(5,5,6)\), and costs \(c=(1,4,5)\). The thresholds are \(t_1=1/5\), \(t_2=4/5\), and \(t_3=5/6\). Thus, as the total contract level
\(A\) increases, the demand path is
\(
\emptyset \to \{1\} \to \{1,2\} \to \{1,2,3\}.
\)

Consider the candidate \(A=1/5\), which implements \(S=\{1\}\). Since \(n=3\), the symmetric contract is \(\alpha=A/n=1/15\). Therefore, each principal's current utility is
\[
(1-\alpha)f(\{1\})=
\left(1-\frac{1}{15}\right)5
=
\frac{14}{3}.
\]

First, consider the neighboring deviation, which reaches \(\{1,2\}\). To reach \(A'=4/5\), the deviating principal must choose
\(
\alpha'=\frac{4}{5}-2\cdot\frac{1}{15}
=
\frac{2}{3}.
\)
Its utility after this deviation is
\[
(1-\alpha')f(\{1,2\})
=
\left(1-\frac{2}{3}\right)10
=
\frac{10}{3}
<
\frac{14}{3}.
\]
So the deviation to the neighboring demand region is not profitable.

However, the principal can skip this region and deviate directly to \(\{1,2,3\}\). To reach \(A'=5/6\), it must choose
\(
\alpha'=\frac{5}{6}-2\cdot\frac{1}{15}
=
\frac{7}{10}.
\)
Its utility then becomes
\[
(1-\alpha')f(\{1,2,3\})
=
\left(1-\frac{7}{10}\right)16
=
\frac{24}{5}
>
\frac{14}{3}.
\]
Thus this deviation is profitable.

Therefore, the candidate \(A=1/5\) is not stable, even though the deviation to the neighboring demand region is not profitable. This shows that equilibrium verification cannot be restricted to neighboring demand regions. The filtering
procedure must consider all reachable maximum-reward demand regions.

\end{example}

We now turn to the hardness result. Our proof is based on a coverage-gap promise problem of Ezra et
al.~\cite{ezra2023approximability}, which extends Feige's hardness result for maximum
coverage~\cite{feige1998threshold}.

A coverage function is specified by a universe \(U\), positive weights
\(\{w_u\}_{u\in U}\), and a mapping \(h:P\to 2^U\). 
Its value on a set \(S\subseteq P\) is the total weight of the elements covered by \(S\):
\(
f(S)=
\sum_{u\in U}
w_u\cdot{\mathds{1}}[\exists i\in S\text{ such that }u\in h(i)].
\)
A normalized unweighted coverage function is the special case where \(w_u=1/|U|\) for every
\(u\in U\), or equivalently,
\(
f(S)=
\frac{1}{|U|}
\left|
\bigcup_{i\in S}h(i)
\right|.
\)
Coverage functions are submodular.

We use the following promise problem, which we refer to as Extended Coverage Gap.

\begin{proposition}[Ezra et al.~\cite{ezra2023approximability}]
\label{prop:extended-coverage-gap}
Let $k$ be an integer, and $f:2^P\to[0,1]$ a normalized unweighted coverage function satisfying
\(f(\{i\})=1/k\) for every \(i\in P\). Suppose that for any fixed \(M>1\) and every
\(0<\eps<e^{-1}\), exactly one of the following holds:
\begin{enumerate}
    \item There exists \(S\subseteq P\) such that \(|S|=k\) and \(f(S)=1\).
    \item For every \(S\subseteq P\) such that \(|S|=\beta k\), if \(\beta\le M\), then
    \(f(S)\le 1-e^{-\beta}+\eps\).
\end{enumerate}
Then, given an input for the problem, it is NP-hard to determine which of the two conditions is
satisfied.
\end{proposition}

We say that an algorithm is a \(\rho\)-approximation, for \(\rho\in(0,1]\), if it always returns a
stable outcome with company utility at least \(\rho\) times the optimal stable company utility, if one
exists.

We can now state our hardness result.

\begin{theorem}
\label{thm:submodular-hardness}
Unless \(\mathrm{P}=\mathrm{NP}\), no polynomial-time algorithm with value-oracle access can
guarantee a \(1/3\)-approximation for the optimal stable outcome in the symmetric setting with
additive costs and submodular rewards. The result holds even for normalized unweighted coverage
functions.
\end{theorem}

\begin{proof}
We reduce from Extended Coverage Gap defined in Proposition~\ref{prop:extended-coverage-gap}, using \(M=2\) and \(\eps=1/100\). Let \(k\) and \(f:2^P\to[0,1]\) be the resulting normalized unweighted coverage instance.
We may restrict attention to instances with \(n=|P|\ge 3\). This does not affect NP-hardness.

We construct a symmetric multi-principal instance with the same reward function \(f\). Since \(f\) is a normalized unweighted coverage function, it is  submodular. The cost function is additive, with \(c_i=n/(2k)\) for every \(i\in P\). Thus, \(c_S=n|S|/(2k)\) for every \(S\subseteq P\).

For a contract vector $\veca$, write \(A=\sum_{i\in P}\alpha_i\). In the symmetric setting, the agent's utility and the company utility are \(U_A(\veca,S)=Af(S)-n|S|/(2k)\) and \(U_C(\veca,S)=(n-A)f(S)\).

Let \(\mathrm{OPT}\) denote the maximum company utility over all stable outcomes
in the constructed symmetric multi-principal instance. We now show the two
directions:
\begin{enumerate}
    \item Assume first that the coverage instance is a yes-instance. Then there exists \(S^\star\subseteq P\) such that \(|S^\star|=k\) and \(f(S^\star)=1\). Set \(\alpha_i=1/2\) for every \(i\in P\). Then \(A=n/2\).

We first show that \(S^\star\) is implementable. Since \(f\) is submodular, and since \(f(\{i\})=1/k\) for every \(i\in P\), for every \(T\subseteq P\) we have \(f(T)\le \sum_{i\in T}f(\{i\})=|T|/k\). 
Therefore \(U_A(\veca,T)=\frac n2 f(T)-n|T|/(2k)\le 0\). On the other hand, \(U_A(\veca,S^\star)=\frac n2-\frac{nk}{2k}=0\). Hence \(S^\star\) is one of the agent's best responses, and is therefore implementable.%

We next prove stability. Fix a principal \(j\), and consider a valid deviation \(\alpha'_j\in[0,1]\), while all other principals keep their contracts equal to \(1/2\). Let \(A'\) be the resulting total contract level.

If \(\alpha'_j<1/2\), then \(A'<n/2\). For every nonempty \(T\subseteq P\), using \(f(T)\le |T|/k\), we get \(U_A(\veca',T)=A'f(T)-n|T|/(2k)\le (A'-n/2)|T|/k<0\). The empty set gives the agent utility \(0\), so after this deviation the agent uniquely chooses \(\emptyset\). The deviating principal's utility is therefore \(0\), while its original utility was \((1-1/2)f(S^\star)=1/2\). Thus, such a deviation is not profitable.

If \(\alpha'_j\ge 1/2\), then for every subset \(T\) implemented after the deviation, the deviating principal's utility is \((1-\alpha'_j)f(T)\le 1-\alpha'_j\le 1/2\). This is at most its original utility, which is \(1/2\). Thus no valid deviation is profitable.

It follows that \((\veca,S^\star)\) is stable. Its company utility is \(U_C(\veca,S^\star)=(n-n/2)f(S^\star)=n/2\). Hence in the yes case \(\mathrm{OPT}\ge n/2\).

\item Now assume that the coverage instance is a no-instance. We show that every implementable outcome has company utility strictly below \(n/6\). Let \((\veca,S)\) be any implementable outcome, let \(A=\sum_{i\in P}\alpha_i\), and define \(a=A/n\) and \(x=|S|/k\).

Since \(S\) is weakly preferred by the agent to \(\emptyset\), we have \(Af(S)-n|S|/(2k)\ge 0\). Dividing by \(n\), this gives \(af(S)\ge x/2\).
Because \(a\le 1\) and \(f(S)\le 1\), it follows that \(x\le 2\). Therefore, the second case of  Proposition~\ref{prop:extended-coverage-gap} applies to \(S\), and gives \(f(S)\le 1-e^{-x}+1/100\).

We now bound the company utility. Since \(af(S)\ge x/2\), 
\[ \frac{U_C(\veca,S)}{n} = (1-a)f(S) = f(S)-af(S) \le f(S)-\frac{x}{2} \le 1-e^{-x}+\frac{1}{100}-\frac{x}{2}. \]
The function \(h(x)=1-e^{-x}+1/100-x/2\) is concave on \([0,2]\). Its maximum on \([0,2]\) is attained at \(x=\ln 2\). Therefore \(h(x)<1/6\). Hence, \(U_C(\veca,S)<n/6\).

Thus, in the no case, every implementable outcome, and in particular every stable outcome, has company utility strictly below \(n/6\).

It remains to verify that the constructed instances always admit a stable outcome. Consider the zero contract, \(\alpha_i=0\) for every \(i\in P\), and the implemented subset \(\emptyset\). The empty set is implemented because every nonempty set has negative cost and receives no payment. If one principal deviates to some \(\alpha'_j\in[0,1]\), then the new total contract level is \(A'=\alpha'_j\le 1<n/2\), since \(n\ge 3\). As before, every nonempty \(T\subseteq P\) satisfies \(U_A({\veca}',T)\le (A'-n/2)|T|/k<0\). Hence the agent still chooses \(\emptyset\), and the deviating principal receives utility \(0\). It follows that the zero contract implementing \(\emptyset\) is stable.

\end{enumerate}

Suppose now that there is a polynomial-time \(1/3\)-approximation algorithm with value-oracle access. Run it on the constructed instance. In the yes case, \(\mathrm{OPT}\ge n/2\), so the algorithm must return a stable outcome with company utility at least \(n/6\). In the no case, every stable outcome has company utility strictly below \(n/6\).
Therefore, comparing the returned utility with \(n/6\) distinguishes the two cases of Extended Coverage Gap in polynomial time, contradicting Proposition~\ref{prop:extended-coverage-gap} unless \(P=NP\).
\end{proof}

\subsection{Approximation with Relaxed Stability and Demand Oracle}
\label{subsec:relaxed-stability}

The previous section shows that exact optimization can be hard in the symmetric setting. We therefore ask whether, with demand-oracle access and a relaxed stability requirement, one can efficiently obtain an approximate solution with company utility close to the optimal stable outcome.

For \(\eps\ge 0\), we say that an outcome \((\veca,S)\) is \textit{\(\eps\)-stable} if \(\veca\) implements \(S\), and no principal can improve its utility by more than \(\eps\) by a unilateral valid  deviation. That is, for every principal \(j\in P\), every valid deviation \(\alpha'_j\in[0,1]\), and every subset \(S'\subseteq P\) implemented after this deviation, we require \((1-\alpha_j)f(S)\ge (1-\alpha'_j)f(S')-\eps\). Exact stability is the special case \(\eps=0\).

By the Equal-Share Lemma, when comparing to the best exact stable outcome, we may assume that this outcome is symmetric. Thus, in the proof below, the search is over total contract levels \(A=\sum_i\alpha_i\). For a total level \(A\), let \(\mathcal{I}(A)=\arg\max_{S\subseteq P}\{Af(S)-c_S\}\) be the subsets implemented at \(A\). If one principal deviates from a symmetric contract with total level \(A\) to \(\beta\in[0,1]\), the new total level is \(\frac{n-1}{n}A+\beta\). Therefore define the best deviation value
\[
\mathcal{D}(A)=
\max_{\beta\in[0,1]}
\max_{T\in\mathcal{I}\left(\frac{n-1}{n}A+\beta\right)}
(1-\beta)f(T)
\]
A symmetric candidate \((\veca,S)\), where \(A=n\alpha\) and \(S\in\mathcal{I}(A)\), is \(\eps\)-stable if \(\mathcal{D}(A)\le (1-A/n)f(S)+\eps\).

\begin{theorem}
\label{thm:relaxed-stability-approx}
Assume that costs are additive and that \(0\le f(S)\le M\) for every \(S\subseteq P\), where \(M\) is known. Suppose an exact stable outcome exists, and let \(\mathrm{OPT}\) be the optimal company utility among exact stable outcomes in the symmetric setting.

Given value-oracle and demand-oracle access to \(f\), for every \(\eps, \tau\in(0,1]\), there is an algorithm that returns an \(M(\eps+\tau)\)-stable outcome with company utility at least \( \mathrm{OPT}-M\tau. \)
The algorithm uses polynomially many value and demand queries in \(n\), \(1/\tau\), and \(1/\eps\).
\end{theorem}

For normalized rewards, \(M=1\), Theorem~\ref{thm:relaxed-stability-approx} returns an \((\tau + \eps)\)-stable outcome with company utility at least \(\mathrm{OPT}-\tau\).
The proof uses two main ideas. First, a right-shift argument shows that if \((A,S)\) is exactly stable, then moving slightly to the right, to a nearby total level \(A^+\ge A\), creates only small additive instability and loses only small company utility. Second, although \(\mathcal{D}(A)\) involves infinitely many possible deviations, it can be upper-bounded by using demand queries on a grid of possible total levels reached after a deviation. 

\begin{lemma}
\label{lem:right-shift-relaxed}
Assume \(0\le f(S)\le 1\) for every \(S\subseteq P\). Let \((\veca,S), A=n\alpha\) be an exact
stable symmetric outcome. Let \(A^+=A+\delta\le n\), where \(\delta>0\),
and let \(S^+\in\mathcal{I}(A^+)\). Then
\[
\mathcal{D}(A^+)\le \left(1-\frac{A^+}{n}\right)f(S^+)+\delta  
\quad\text{and}\quad
U_C(A^+,S^+)\ge U_C(A,S)-\delta .
\]
\end{lemma}

\begin{proof}
Since \(S\in\mathcal{I}(A)\) and \(S^+\in\mathcal{I}(A^+)\),
\[
Af(S)-c_S\ge Af(S^+)-c_{S^+}
\quad\text{and}\quad
A^+f(S^+)-c_{S^+}\ge A^+f(S)-c_S .
\]
Adding the inequalities gives \((A^+-A)(f(S^+)-f(S))\ge 0\), and since \(A^+ \ge A\) we get \(f(S^+)\ge f(S)\). Hence
\[
U_C(A^+,S^+)=(n-A^+)f(S^+)
\ge (n-A-\delta)f(S)
\ge U_C(A,S)-\delta .
\]

It remains to bound \(\mathcal{D}(A^+)\). Write \(\alpha=A/n\),
\(\alpha^+=A^+/n\), \(B=(n-1)A/n\), and \(B^+=(n-1)A^+/n\). Then
\(B^+=B+h\), where \(h=(n-1)\delta/n\).

Consider any \(\beta\in[0,1]\) and any \(T\in\mathcal{I}(B^++\beta)\). 

If
\(\beta+h>1\), then \(1-\beta<h\le\delta\), so
\(
(1-\beta)f(T)\le\delta\le (1-\alpha^+)f(S^+)+\delta .
\)

Assume \(\beta+h\le 1\), and let \(\beta'=\beta+h\). Since \(\beta'\in[0,1]\) and \(B+\beta'=B^++\beta\), the subset \(T\) is
implemented at the total level reached from \(A\) when one principal deviates to
\(\beta'\). By exact stability of \((\veca,S)\),
\[
(1-\beta')f(T)\le(1-\alpha)f(S).
\]
Therefore
\[
(1-\beta)f(T)
=
(1-\beta')f(T)+h f(T)
\le
(1-\alpha)f(S)+h .
\]
Since \(f(S^+)\ge f(S)\), \(f(S)\le 1\), and \(\alpha = \frac{A}{n}=\frac{A^+-\delta}{n} = \alpha^+-\frac{\delta}{n}\), we have
\[
(1-\alpha)f(S)\le (1-\alpha^+)f(S^+)+\frac{\delta}{n}.
\]
Thus
\[
(1-\beta)f(T)
\le
(1-\alpha^+)f(S^+)+\frac{\delta}{n}+h
=
(1-\alpha^+)f(S^+)+\delta .
\]
Taking the maximum over \(\beta\in[0,1]\) and
\(T\in\mathcal{I}(B^++\beta)\) gives the claim.
\end{proof}

\begin{lemma}
\label{lem:grid-dev-upper-bound}
Assume \(0\le f(S)\le 1\) for every \(S\subseteq P\). Fix \(A\in(0,n]\), and let
\(B=(n-1)A/n\). For \(\gamma\in(0,1]\), define
\[
H_\gamma(A)=
\left\{B+k\gamma:k=1,\ldots,\left\lfloor\frac{1}{\gamma}\right\rfloor\right\}
\cup\{B+1\}.
\]
For every grid point \(g\in H_\gamma(A)\), let \(S_g\in\mathcal{I}(g)\), and define
\[
V_\gamma(A)=
\max_{g\in H_\gamma(A)}
\left(1-(g-B)\right)f(S_g).
\]
Then \(V_\gamma(A)\le \mathcal{D}(A)\le V_\gamma(A)+\gamma\).
\end{lemma}

\begin{proof}
The inequality \(V_\gamma(A)\le \mathcal{D}(A)\) holds because every
\(g\in H_\gamma(A)\) corresponds to the valid deviation \(\beta=g-B\).

For the other direction, fix \(\beta\in[0,1]\), and let
\(T\in\mathcal{I}(B+\beta)\). 
If \(\beta=1\), then \((1-\beta)f(T)=0\). Since \(B+1\in H_\gamma(A)\), the
definition of \(V_\gamma(A)\) implies \(V_\gamma(A)\ge 0\), and therefore
\(
(1-\beta)f(T)=0\le V_\gamma(A)+\gamma .
\)

Otherwise, let \(g\in H_\gamma(A)\) be the first grid point
strictly larger than \(B+\beta\). Then \(0<g-(B+\beta)\le\gamma\). Since
\(T\in\mathcal{I}(B+\beta)\) and \(S_g\in\mathcal{I}(g)\),
\[
(B+\beta)f(T)-c_T\ge(B+\beta)f(S_g)-c_{S_g}
, \qquad
g f(S_g)-c_{S_g}\ge g f(T)-c_T .
\]
Adding the inequalities gives \((g-B-\beta)(f(S_g)-f(T))\ge0\), so \(f(S_g)\ge f(T)\). Therefore
\(
(1-\beta)f(T)\le(1-\beta)f(S_g).
\)

Since \(1-\beta\le 1-(g-B)+\gamma\) and \(f(S_g)\le1\),
\[
(1-\beta)f(T)
\le
\left(1-(g-B)\right)f(S_g)+\gamma
\le
V_\gamma(A)+\gamma .
\]
Taking the maximum over all \(\beta\) and \(T\) gives
\(\mathcal{D}(A)\le V_\gamma(A)+\gamma\).
\end{proof}

\begin{proof}[Proof of Theorem~\ref{thm:relaxed-stability-approx}]
First assume \(M=1\). Since costs are additive, for every \(A>0\), a set in
\(\mathcal{I}(A)\) can be found by one demand query for \(f\) with prices
\(p_i=c_i/A\), because
\(
Af(S)-c_S
=
A\left(f(S)-\sum_{i\in S}\frac{c_i}{A}\right).
\)

\begin{algorithm}[tbp]
\caption{Relaxed Symmetric Approximation}
\label{alg:relaxed-symmetric-approx}
\begin{algorithmic}[1]
\Require Parameters \(\tau,\eps\in(0,1]\), value-oracle and demand-oracle access to \(f\), where \(0 \le f(S) \le 1\) for every \(S \subseteq P\)
\Ensure A \((\tau+\eps)\)-stable outcome

\State \(G_\tau \gets
\left\{k\tau:k=1,\ldots,\left\lfloor n/\tau\right\rfloor\right\}
\cup\{n\}\)
\State \(\mathcal{C}\gets\emptyset\)

\For{each \(A\in G_\tau\)}
    \State Query demand at total level \(A\), and let \(S(A)\in\mathcal{I}(A)\) be the returned set
    \State \(U_P(A)\gets \left(1-\frac{A}{n}\right)f(S(A))\)
    \State \(B\gets \frac{n-1}{n}A\)
    \State \(V\gets 0\)
    \State \(H_\eps(A)\gets
    \left\{B+k\eps:k=1,\ldots,\left\lfloor 1/\eps\right\rfloor\right\}
    \cup\{B+1\}\)
    \For{each \(g\in H_\eps(A)\)}
        \State Query demand at total level \(g\), and let \(S_g\in\mathcal{I}(g)\) be the returned set
        \State \(V\gets \max\left\{V,\left(1-(g-B)\right)f(S_g)\right\}\)
    \EndFor
    \If{\(V\le U_P(A)+\tau\)}
        \State Add \((A,S(A))\) to \(\mathcal{C}\)
    \EndIf
\EndFor

\State \Return an outcome \((A,S(A))\in\mathcal{C}\) maximizing \(U_C(A,S(A))\)
\end{algorithmic}
\end{algorithm}

Run Algorithm~\ref{alg:relaxed-symmetric-approx}. For every \(A\in G_\tau\), the
value \(V\) computed by the algorithm is exactly \(V_\eps(A)\) from
Lemma~\ref{lem:grid-dev-upper-bound}. If \((A,S(A))\) is accepted by the algorithm, then using Lemma~\ref{lem:grid-dev-upper-bound}
\[
\mathcal{D}(A)
\le
V_\eps(A)+\eps
\le
U_P(A)+\tau+\eps .
\]
Therefore, every accepted candidate is
\((\tau+\eps)\)-stable.

It remains to prove that the algorithm accepts a candidate with sufficient
company utility. Let \((\veca^\star,S^\star)\) be an optimal exact stable
outcome. By the Equal-Share Lemma, we may assume that it is symmetric. Let
\(A^\star=\sum_i\alpha^\star_i\).

If \(A^\star=n\), then \(\mathrm{OPT}=0\). We show that the candidate \(A=n\) is
accepted. Under the symmetric contract with total level \(n\), every principal offers \(\alpha=1\), so its current utility is \(0\). Exact stability of
\((n,S^\star)\) implies that every valid deviation gives utility at most \(0\).
Since rewards are nonnegative, every deviation utility is also nonnegative.
Hence \(\mathcal{D}(n)=0\). By Lemma~\ref{lem:grid-dev-upper-bound},
\(V_\eps(n)\le \mathcal{D}(n)=0\). Since \(V_\eps(n)\ge 0\), we get
\(V_\eps(n)=0\). Therefore \(V_\eps(n)\le U_P(n)+\tau\), so \(A=n\) is accepted.

Assume now that \(A^\star<n\). Let \(A_g\) be the first grid point strictly
larger than \(A^\star\). Then \(0<A_g-A^\star\le\tau\). By
Lemma~\ref{lem:right-shift-relaxed}, the candidate \((A_g,S(A_g))\) satisfies
\[
\mathcal{D}(A_g)\le U_P(A_g)+\tau
\quad\text{and}\quad
U_C(A_g,S(A_g))\ge \mathrm{OPT}-\tau .
\]
By Lemma~\ref{lem:grid-dev-upper-bound}, \(V_\eps(A_g)\le\mathcal{D}(A_g)\).
Therefore \(V_\eps(A_g)\le U_P(A_g)+\tau\), so \(A_g\) is accepted.

Thus, in all cases, the algorithm accepts at least one candidate. Since it
returns an accepted candidate maximizing company utility, the returned outcome
has company utility at least \(\mathrm{OPT}-\tau\). As shown above, every
accepted candidate is \((\tau+\eps)\)-stable.

The grid \(G_\tau\) has \(O(n/\tau)\) points. For each \(A\), the algorithm uses
\(O(1/\eps)\) demand and value queries to compute \(V_\eps(A)\). Hence the total
number of oracle queries is \(O(n/(\tau\eps))\).

Now let \(M>0\). Apply the normalized result to \(\tilde f=f/M\) and
\(\tilde c_S=c_S/M\). This scaling preserves the agent's best responses and
exact stability, since \(A\tilde f(S)-\tilde c_S=(Af(S)-c_S)/M\). It also scales
company utilities by \(1/M\). Therefore the normalized guarantee gives an
outcome that is \(M(\tau+\eps)\)-stable in the original instance and has company
utility at least \(\mathrm{OPT}-M\tau\).
\end{proof}

% ===== Source: non-symmetric.tex =====
\section{Non-Symmetric Reward Functions}
\label{sec:nonsymmetric}
\label{subsec:nonsymmetric-hardness}

We now turn to non-symmetric reward functions, where different principals may derive different rewards from the same subset chosen by the agent. In this setting, the total contract level \(A=\sum_i\alpha_i\) no longer captures the agent's incentives or the company objective, and the Equal Share Lemma does not apply directly. We first show why equal shares can fail, then show that the general non-symmetric additive setting is already hard, and then identify three tractable special cases.

\subsection{The Failure of Equal Shares and Hardness of General Additive Rewards}
\label{subsec:failure-equal-shares}
The Equal Share Lemma from the symmetric setting does not extend to the
non-symmetric setting. We show this using a simple instance of the weighted
additive model, which we study in detail in Subsection~\ref{subsec:weighted-additive}.

In this model, each principal $i$ has value $r_i$ for being included in the chosen set, and the selected subset creates a common value \(R(S)=\sum_{j\in S}r_j\). Principal \(i\) receives a weighted share \(f_i(S)=w_iR(S)\). For a contract vector $\veca$, the agent's utility depends on the effective contract level \( A=\sum_i \alpha_iw_i. \)
In the maximum-reward best response, principal \(j\) is selected whenever \(A\ge t_j\), where \(t_j=c_j/r_j\), defined as principal $j$'s threshold.
Example~\ref{ex:equal-share-failure} shows that averaging contracts may preserve the agent's behavior and the company utility, but destroy  principals' equilibrium.

\begin{example}[Failure of Equal Shares]
\label{ex:equal-share-failure}
Consider two principals with normalized weights. Principal \(1\) has \(w_1=100/101\), \(r_1=1\), and \(c_1=50/101\), while principal \(2\) has \(w_2=1/101\), \(r_2=199\), and \(c_2=19900/101\). Thus \(w_1+w_2=1\), and the thresholds are \(t_1=50/101\) and \(t_2=100/101\). Hence the maximum-reward best response is \(\emptyset\) for \(A<50/101\), \(\{1\}\) for \(50/101\le A<100/101\), and \(\{1,2\}\) for \(A\ge100/101\).

The asymmetric contract \((\alpha_1,\alpha_2)=(0.5,0)\) gives \(A=50/101\), so it implements \(\{1\}\). (The only other best response at this contract is \(\emptyset\), which gives both principals utility \(0\).) This outcome is stable: principal \(1\) cannot decrease its contract without inducing \(\emptyset\), while any increase that keeps \(\{1\}\) implementable only decreases its utility. Reaching \(\{1,2\}\) requires \(\alpha'_1=1\), which gives it utility \(0\). Principal \(2\) can increase \(A\) only up to \(51/101<100/101\), so it cannot change the implemented subset.

Now average the contracts while preserving \(A=50/101\). Since \(w_1+w_2=1\), this gives \(\tilde{\alpha}=50/101\). The averaged contract still implements \(\{1\}\) and preserves the company utility, but it is not stable. Principal \(1\) can deviate to \(\alpha'_1=\tilde{\alpha}+1/2=201/202\), making \(A'=(201/202)(100/101)+(50/101)(1/101)=100/101\), so \(\{1,2\}\) is implementable. Its utility increases from \((1-50/101)(100/101)\cdot1=5100/10201\) to \((1-201/202)(100/101)\cdot200=10000/10201\). Thus averaging preserves implementation, but not necessarily equilibrium.
\end{example}

The previous example shows that the Equal-Share Lemma cannot be used in the non-symmetric setting. We now show that the general non-symmetric additive setting is  already hard. In this setting, each principal has an additive reward function $f_i(S)=\sum_{j\in S} r_{ij}$,
where \(r_{ij}\ge 0\) is the reward that principal \(i\) receives when the agent includes principal \(j\) in the selected subset.

\begin{theorem}
\label{thm:nonsymmetric-additive-hardness} In the non-symmetric additive setting with additive cost function, computing an optimal stable outcome is weakly NP-hard. \end{theorem} 

The main idea of the reduction is to turn continuous contracts into a discrete choice. In our model, each contract value \(\alpha_i\) can be any number in \([0,1]\). The construction of the reduction  makes every contract behave as if it has only two relevant values: \(0\) or \(1/2\). Intuitively, choosing \(\alpha_i=1/2\) means that item \(i\) is selected for the subset-sum solution, while choosing \(\alpha_i=0\) means that it is not selected. The auxiliary principals \(h_i\) and \(\ell_i\) are used to enforce this behavior.

\begin{proof}
We reduce from \textsc{Subset Sum}. 

Let \(x_1,\ldots,x_n\) be positive integers and  let \(B\) be a target value. The question is whether there exists a subset \(T\subseteq\{1,\ldots,n\}\) such that \(\sum_{i\in T}x_i=B\). 

Let \(X_{\mathrm{sum}}=\sum_{i=1}^n x_i\).
We assume \(0<B\le X_{\mathrm{sum}}\), since otherwise the instance is trivial.

We construct a non-symmetric additive contract instance. There are item principals \(1,\ldots,n\), one special principal \(0\), and two auxiliary principals \(h_i,\ell_i\) for every item \(i\). 

Thus \(P=\{0,1,\ldots,n\}\cup\{h_i,\ell_i:i=1,\ldots,n\}\). 

Rewards are defined as follows.
For every item principal \(i\), set \(r_{i0}=x_i\), \(r_{i h_i}=1\), and \(r_{i\ell_i}=1\). All other rewards are zero. In particular, the special principal and all auxiliary principals have zero reward everywhere. 

The costs are \(c_0=B/2\), \(c_{h_i}=0\), \(c_{\ell_i}=1/2\), and \(c_i=1\) for every item principal \(i\). 

Since all rewards for including the item principals themselves are zero and their costs are positive, they are never included in an agent best response.

We first record the agent's behavior. For a contract vector $\veca$, the agent's utility contribution from including \(h_i\) is \(\alpha_i\), so \(h_i\) can always be included in a best response. %

The agent's utility contribution from including \(\ell_i\) is \(\alpha_i-1/2\), so \(\ell_i\) can be included in a best-response %
if and only if \(\alpha_i\ge 1/2\). 

The agent's utility contribution from including the special principal \(0\) is \(\sum_{i=1}^n\alpha_i x_i-B/2\), so \(0\) can be included in a best
response %
if and only if \(\sum_{i=1}^n\alpha_i x_i\ge B/2\). 

Define the target utility \(K=n+X_{\mathrm{sum}}-B/2\).\\

Assume first that the \textsc{Subset Sum} instance is a yes-instance, and let \(T\subseteq\{1,\ldots,n\}\) satisfy \(\sum_{i\in T}x_i=B\). 

We define the contract vector as follows:
\[
\alpha_i=
\begin{cases}
\frac12 & i\in T,\\
0 & i\notin T.
\end{cases}
\]
For the special principal and the auxiliary principals, set their contracts to \(0\).

Then \(\sum_{i=1}^n\alpha_i x_i=\sum_{i\in T}x_i/2=B/2\). Hence there is a best response containing \(0\) and every \(h_i\), and containing \(\ell_i\) exactly for \(i\in T\). We take this subset as the implemented subset.

The company utility is \(K\): Indeed, if \(i\notin T\), then only \(h_i\) is included from the auxiliary pair, and principal \(i\)'s utility from the auxiliary part is
\((1-\alpha_i)r_{i h_i}=1\). 
If \(i\in T\), then both \(h_i\) and \(\ell_i\) are included, and principal \(i\)'s utility from the auxiliary part is \((1-\alpha_i)(r_{i h_i}+r_{i\ell_i})=(1/2)\cdot 2=1\). Hence the total auxiliary contribution is \(n\). 

The contribution from the inclusion of \(0\) is \(\sum_{i=1}^n(1-\alpha_i)x_i=X_{\mathrm{sum}}-\sum_{i=1}^n\alpha_i x_i =X_{\mathrm{sum}}-B/2\). Therefore the total company utility is \(n+X_{\mathrm{sum}}-B/2=K\).

We now prove stability. At the current contract, any other best response can only omit some elements from the implemented subset, and therefore cannot increase any principal's utility.  Fix an item principal \(i\). 

If \(i\in T\), then \(\alpha_i=1/2\), and its current utility is \((1/2)(1+1+x_i)=1+x_i/2\). If it decreases to some \(\alpha'_i<1/2\), then \(\ell_i\) is no longer included, and since the constraint for including \(0\) was tight, \(0\) is no longer included either. Its deviating utility is therefore at most \((1-\alpha'_i)r_{i h_i}\le 1<1+x_i/2\). If it increases to some \(\alpha'_i>1/2\), then \(h_i\), \(\ell_i\), and \(0\) remain included, but it pays a larger fraction, so its utility becomes \((1-\alpha'_i)(2+x_i)\), which is strictly smaller than \((1/2)(2+x_i)=1+x_i/2\). Thus no selected item principal has a profitable valid deviation.

If \(i\notin T\), then \(\alpha_i=0\), and its current utility is \(1+x_i\), because \(h_i\) and \(0\) are included while \(\ell_i\) is not. If it deviates to \(0<\alpha'_i<1/2\), then \(\ell_i\) is still not included and \(0\) remains included, so its utility becomes \((1-\alpha'_i)(1+x_i)<1+x_i\). If it deviates to \(\alpha'_i\ge 1/2\), then \(\ell_i\) can become included and \(0\) remains included, but its utility is at most \((1/2)(2+x_i)=1+x_i/2<1+x_i\). Thus no unselected item principal has a profitable valid deviation. 

Finally, the special principal and all auxiliary principals have zero reward everywhere, so they cannot gain by changing their contracts. Hence the constructed outcome is stable
and has company utility \(K\). \\

Conversely, suppose there exists a stable outcome with company utility at least \(K\). The following upper bound applies to any outcome. 

Fix an item principal \(i\). If \(\alpha_i<1/2\), then \(\ell_i\) is not included, so the auxiliary contribution of principal \(i\) is at most \((1-\alpha_i)r_{i h_i}\le 1\), with equality only when \(\alpha_i=0\). If \(\alpha_i\ge 1/2\), then both \(h_i\) and \(\ell_i\) may be included, so the auxiliary contribution is at most \((1-\alpha_i)(r_{i h_i}+r_{i\ell_i})=2(1-\alpha_i)\le 1\), with equality only when \(\alpha_i=1/2\). Therefore the total auxiliary contribution is at most \(n\), and equality is possible only if \(\alpha_i\in\{0,1/2\}\) for every item principal \(i\).

If the special principal \(0\) is not included, then the total company utility is at most \(n<K\), because \(0<B\le X_{\mathrm{sum}}\). Hence \(0\) must be included. Therefore \(\sum_{i=1}^n\alpha_i x_i\ge B/2\), and the contribution from \(0\) is \(\sum_{i=1}^n(1-\alpha_i)x_i =X_{\mathrm{sum}}-\sum_{i=1}^n\alpha_i x_i\le X_{\mathrm{sum}}-B/2\). 

Combining this with the auxiliary bound, the total company utility is at most \(n+X_{\mathrm{sum}}-B/2=K\). Since the outcome has utility at least \(K\), equality must hold everywhere. Thus \(\alpha_i\in\{0,1/2\}\) for every item principal \(i\), and \(\sum_{i=1}^n\alpha_i x_i=B/2\).

Define \(T=\{i:\alpha_i=1/2\}\). Then \(\sum_{i\in T}x_i=B\), so the original \textsc{Subset Sum} instance is a yes-instance. 

We have shown that the \textsc{Subset Sum} instance is a yes-instance if and only if the constructed contract instance has a stable outcome with company utility at least \(K\).
Therefore computing an optimal stable outcome is weakly NP-hard.
\end{proof}

This hardness result is robust to giving the algorithm demand oracle access.
The reason is that, in the additive setting, the agent's best response is already computable in polynomial time. 
Thus, unlike the symmetric settings studied in Section~\ref{sec:symmetric}, %
the general non-symmetric additive setting is already hard. We therefore identify tractable special cases.

\subsection{Individual Selection Rewards}
\label{subsec:nonsymmetric-setting1}

We first consider a simple non-symmetric setting in which each principal benefits only if the agent works for that principal. This captures cases where the selected subset consists of independent tasks or departments: principal \(i\) gets value \(r_i\) exactly when \(i\) is selected, and gets no value otherwise. In this case, both the agent's utility and the stability constraints separate across principals.

\begin{theorem}
\label{thm:nonsymmetric-setting1}
Consider the non-symmetric setting with additive costs and with rewards:
\[
f_i(S)=
\begin{cases}
r_i & \text{if } i\in S,\\
0 & \text{otherwise}.
\end{cases}
\]
Assume \(r_i>0\) for every \(i\in P\). Then an optimal stable outcome can be computed in \(O(n)\) time. In particular, one optimal stable outcome is obtained by selecting \(S^*=\{i\in P:r_i\ge c_i\}\), setting \(\alpha_i^*=c_i/r_i\) for every \(i\in S^*\), and setting \(\alpha_i^*=0\) for every \(i\notin S^*\).
\end{theorem}

\begin{proof}
For each principal \(i\), define \(d_i(\alpha_i)=\alpha_i r_i-c_i\). Since costs are additive and \(f_i(S)=r_i\) exactly when \(i\in S\), the agent's utility from a subset \(S\) is \(U_A(\veca,S)=\sum_{i\in S}d_i(\alpha_i)\). Hence the agent's decision separates across principals: a subset \(S\) is implementable if \(d_i(\alpha_i)\ge0\) for every \(i\in S\), and \(d_i(\alpha_i)\le0\) for every \(i\notin S\).

Consider the proposed outcome \(S^*=\{i\in P:r_i\ge c_i\}\). If \(i\in S^*\), then \(\alpha_i^*=c_i/r_i\), so \(d_i(\alpha_i^*)=0\). If \(i\notin S^*\), then \(\alpha_i^*=0\), and we have \(d_i(\alpha_i^*)=-c_i\le0\). Therefore \(S^*\) is implemented.

We show stability. Let \(i\in S^*\). Its current utility is \((1-\alpha_i^*)r_i=r_i-c_i\ge 0\). If after a deviation \(i\) is not selected, its utility is \(0\). If \(i\) is selected, implementability requires \(\alpha_i' r_i-c_i\ge0\), so \(\alpha_i'\ge c_i/r_i\). Therefore its deviating utility is at most \((1-c_i/r_i)r_i=r_i-c_i\), which is its current utility. Thus no selected principal has a profitable deviation.

Now let \(i\notin S^*\). Its current utility is \(0\). If after a deviation \(i\) is not selected, its utility remains \(0\). If \(i\) is selected, then implementability again requires \(\alpha_i'\ge c_i/r_i\). Since \(r_i< c_i\) this is not a valid deviation. Thus no unselected principal has a profitable deviation. Hence the proposed outcome is stable.

It remains to prove optimality. In any implementable outcome \((\veca,S)\), if \(i\in S\), then \(\alpha_i r_i-c_i\ge0\), so \(\alpha_i\ge c_i/r_i\). Therefore principal \(i\)'s contribution to company utility is at most \((1-c_i/r_i)r_i=r_i-c_i\). If \(i\notin S\), its contribution is \(0\). Hence every stable outcome satisfies
\[
U_C(\veca,S)\le \sum_{i\in S}(r_i-c_i)\le \sum_{i:r_i\ge c_i}(r_i-c_i).
\]
The proposed outcome attains this bound, since \(U_C(\veca^*,S^*)=\sum_{i\in S^*}(r_i-c_i)\). Therefore it is optimal.

The algorithm scans all principals once, includes \(i\) exactly when \(r_i\ge c_i\), and assigns the corresponding contract. The running time is \(O(n)\).
\end{proof}

\subsection{Weighted Additive Rewards and Interval Filtering}
\label{subsec:weighted-additive}

We next consider a weighted additive setting. Each principal $i$ has value $r_i$ for being included in the selected subset, and the selected subset creates a common value \(R(S)=\sum_{j\in S}r_j\). Each principal receives a fixed weighted share of this common value:
\[
f_i(S)=w_i\sum_{j\in S}r_j=w_iR(S),
\qquad
c_S=\sum_{j\in S}c_j.
\]
One way to view this model is that the selected subset is a joint project, and \(w_i\) represents principal \(i\)'s share of the project's profit. More generally, the weights capture that different departments or stakeholders benefit differently from the same selected projects. We assume \(w_i>0\), \(r_i>0\), and \(c_i\ge0\); degenerate zero cases can be handled separately.

For a contract vector $\veca$, define the total effective contract level \(A=\sum_{i\in P}\alpha_iw_i\). Then the agent's utility from a subset \(S\) is \(U_A(\veca,S)=AR(S)-c_S=\sum_{j\in S}(Ar_j-c_j)\). Hence,  taking a maximum-reward best response, project \(j\) is included whenever \(A\ge t_j\), where \(t_j=c_j/r_j\) is the threshold of principal $j$. We write \(S(A)=\{j\in P:t_j\le A\}\) and \(R(A)=R(S(A))\). Let \(T=\{0\}\cup\{t_j:j\in P\}\) denote the sorted set of distinct threshold values.%

Because equal shares can fail, as we demonstrated in Section~\ref{subsec:failure-equal-shares}, we must search over asymmetric contracts. Still, for weighted additive rewards, the set of agent best responses, as well as the maximum-reward best response \(S(A)\) and its company utility, depend only on \(A=\sum_i\alpha_iw_i\). Therefore, for a fixed candidate value \(A\), the remaining question is whether \(A\) can be distributed among the principals in a stable way. For each principal \(i\), we characterize the set of values of \(\alpha_i\) that survive all unilateral deviations, assuming that the other principals supply the remaining effective level. The next lemma shows that this set is always one interval, using a local version of the deviation-transfer idea from the Equal Share Lemma proof.

\begin{lemma}[Interval structure]
\label{lem:weighted-interval-structure}
Fix a candidate total effective level \(A\) and a principal \(i\) in the weighted additive setting. Let
\( F_i(A)=\left\{\alpha_i\in[0,1]: 0\le A-\alpha_iw_i\le\sum_{j\ne i}w_j\right\} \)
be the set of contract values of principal \(i\) that are compatible with total effective level \(A\). Let \(I_i(A)\subseteq F_i(A)\) be the set of such values for which principal \(i\) has no profitable valid unilateral deviation when \(S(A)\) is the implemented subset. Then \(I_i(A)\) is either empty or a single interval \(I_i(A)=[L_i(A),U_i(A)]\). Moreover, the endpoints \(L_i(A)\) and \(U_i(A)\) can be computed in polynomial time.
\end{lemma}

\begin{proof}
Fix a candidate value \(A\) and a principal \(i\).
For a value \(\alpha_i \in F_i(A)\), the current utility of principal \(i\) is \((1-\alpha_i)w_iR(A)\). If principal \(i\) deviates to \(\alpha_i'\in[0,1]\), the new total effective level is \(A'=A+(\alpha_i'-\alpha_i)w_i\), and the maximum possible deviating utility is
\((1-\alpha_i')w_iR(A')\). Since \(w_i>0\), checking the maximum-reward best response is sufficient for ruling out profitable deviations.

We first prove that \(I_i(A)\) has no gaps. Assume, toward a contradiction, that \(I_i(A)\) is nonempty but is not an interval. Then there exist \(\alpha^-<\beta<\alpha^+\) such that \(\alpha^-,\alpha^+\in I_i(A)\) but \(\beta\notin I_i(A)\). Since \(F_i(A)\) is an interval and \(\alpha^-,\alpha^+\in F_i(A)\), we also have \(\beta\in F_i(A)\). Hence there is a profitable valid deviation \(\beta'\in[0,1]\).
Let \(A'=A+(\beta'-\beta)w_i\). Profitability means
\[
(1-\beta)w_iR(A)<(1-\beta')w_iR(A'),
\]
or equivalently,
\[
(1-\beta)R(A)<(1-\beta')R(A').
\]

First suppose \(A'>A\). Then \(\beta'>\beta\). Define \(\alpha^{-\prime}=\alpha^-+(\beta'-\beta).\)
This is a valid deviation: clearly \(\alpha^{-\prime}\ge0\), and since \(\alpha^-<\beta\), we have \(\alpha^{-\prime}<\beta'\le1\).
The deviation from \(\alpha^-\) to \(\alpha^{-\prime}\) induces the same total effective level \(A'\). Since \(\alpha^-\in I_i(A)\), this transferred deviation is not profitable, so
\[
(1-\alpha^-)R(A)\ge(1-\alpha^{-\prime})R(A').
\]
Let
\(
\Delta=\beta-\alpha^-=\beta'-\alpha^{-\prime}>0.
\)
Substituting \(\alpha^-=\beta-\Delta\) and \(\alpha^{-\prime}=\beta'-\Delta\), and rearranging, gives 
\[
(1-\beta)R(A)
\ge
(1-\beta')R(A')
+\Delta\bigl(R(A')-R(A)\bigr).
\]
Since \(A'>A\), we have \(R(A')\ge R(A)\). Therefore
\(
(1-\beta)R(A)\ge(1-\beta')R(A'),
\)
contradicting the profitability of the deviation from \(\beta\).

Now suppose \(A'<A\). Then \(\beta'<\beta\). Define
\(
\alpha^{+\prime}=\alpha^++(\beta'-\beta).
\)
This is a valid deviation: since \(\alpha^+>\beta\), we have \(\alpha^{+\prime}>\beta'\ge0\), and since \(\beta'-\beta<0\), we have \(\alpha^{+\prime}<\alpha^+\le1\).
The deviation from \(\alpha^+\) to \(\alpha^{+\prime}\) induces the same total effective level \(A'\). Since \(\alpha^+\in I_i(A)\), this transferred deviation is not profitable, so
\[
(1-\alpha^+)R(A)\ge(1-\alpha^{+\prime})R(A').
\]
Let
\(
\Delta=\alpha^+-\beta=\alpha^{+\prime}-\beta'>0.
\)
Substituting \(\alpha^+=\beta+\Delta\) and \(\alpha^{+\prime}=\beta'+\Delta\), and rearranging, gives
\[
(1-\beta)R(A)
\ge
(1-\beta')R(A')
+\Delta\bigl(R(A)-R(A')\bigr).
\]
Since \(A'<A\), we have \(R(A')\le R(A)\). Therefore
\(
(1-\beta)R(A)\ge(1-\beta')R(A'),
\)
again contradicting profitability.

Finally, if \(A'=A\), then \(w_i>0\) implies \(\beta'=\beta\), so the deviating utility equals the current utility and the deviation cannot be profitable. Thus no profitable valid deviation exists from \(\beta\), contradicting \(\beta\notin I_i(A)\). Hence \(I_i(A)\) is either empty or a single interval.

It remains to show that the endpoints can be computed in polynomial time. We do this using the subroutine \textsc{FindInterval}.

\begin{algorithm}[tbp]
\caption{\(\textsc{FindInterval}(A,i,T)\)}
\label{alg:find-legal-interval}
\begin{algorithmic}[1]
\Require Candidate value \(A\), principal \(i\), sorted distinct thresholds
\(T=\{0=A_0,\ldots,A_m\}\)
\Ensure The interval \(I_i(A)\), or \textsc{No Interval}

\State Set \(A_{m+1}\gets\infty\)
\State Initialize an empty list \(\mathcal I\)

\For{each pair of indices \(\ell,u\) with \(0\le \ell\le u\le m\)}
    \State Start with the interval \(J\gets F_i(A)\)

    \State Assume $\alpha'_i = 0$ induces $S(A_\ell)$: Intersect \(J\) with the bounds implied by
    \[
    A_\ell\le A-\alpha_iw_i<A_{\ell+1}.
    \]
    \State Assume $\alpha'_i = 1$ induces $S(A_u)$: Intersect \(J\) with the bounds implied by
    \[
    A_u\le A+w_i(1-\alpha_i)<A_{u+1}.
    \]

    \If{\(J=\emptyset\)}
        \State \textbf{continue}
    \EndIf

    \State Intersect \(J\) with the lower-boundary no-deviation constraint
    \[
    (1-\alpha_i)w_iR(A)\ge w_iR(A_\ell).
    \]

    \For{each threshold \(A'\in T\) with \(A_{\ell+1}\le A'\le A_u\)}
        \If{\(A'=A\)}
            \State \textbf{continue}
        \EndIf
        \State Intersect \(J\) with the no-deviation constraint
        \[
        (1-\alpha_i)w_iR(A)
        \ge
        \left(1-\alpha_i-\frac{A'-A}{w_i}\right)w_iR(A').
        \]
    \EndFor

    \If{\(J\neq\emptyset\)}
        \State Add \(J\) to \(\mathcal I\)
    \EndIf
\EndFor

\If{\(\mathcal I=\emptyset\)}
    \State \Return \textsc{No Interval}
\EndIf

\State \Return
\[
\left[
\min\{L:[L,U]\in\mathcal I\},
\max\{U:[L,U]\in\mathcal I\}
\right].
\]
\end{algorithmic}
\end{algorithm}

\begin{claim}
\label{clm:find-legal-interval}
For fixed \(A\) and \(i\), Algorithm~\ref{alg:find-legal-interval} computes \(I_i(A)\) in polynomial time.
\end{claim}

\begin{claimproof}
Fix \(\alpha_i \in F_i(A)\). The smallest total effective level principal \(i\) can induce is obtained by setting \(\alpha_i'=0\), and equals \(A-\alpha_iw_i\). The largest total effective level it can induce is obtained by setting \(\alpha_i'=1\), and equals \(A+w_i(1-\alpha_i)\). The algorithm enumerates the threshold intervals containing these two boundary values. For fixed \(\ell,u\), the assumptions \(A_\ell\le A-\alpha_iw_i<A_{\ell+1}\) and \(A_u\le A+w_i(1-\alpha_i)<A_{u+1}\) are linear constraints on \(\alpha_i\). These case intervals may be half-open because of the strict upper inequalities. This does not omit any boundary value: if, for example, \(A-\alpha_iw_i=A_{\ell+1}\), then the same value of \(\alpha_i\) is considered in the adjacent case with index \(\ell+1\). Thus the strict inequalities only partition the cases and do not remove boundary points from their union.

Once \(\ell\) and \(u\) are fixed, the threshold regions reachable by legal deviations are fixed. Within one threshold interval, the maximum-reward best response \(S(A')\) %
and the value \(R(A')\) are fixed, while the deviating utility \((1-\alpha_i')w_iR(A')\) is decreasing in \(\alpha_i'\). Therefore, for each reachable threshold region, it is enough to check the smallest legal deviation that reaches it.

The lower boundary deviation \(\alpha_i'=0\) induces a subset with value \(R(A_\ell)\), so the algorithm checks
\[
(1-\alpha_i)w_iR(A)\ge w_iR(A_\ell).
\]
For every reachable threshold \(A'\), the smallest legal deviation reaching it is \(\alpha_i'=\alpha_i+(A'-A)/w_i\), and the corresponding no-deviation condition is exactly
\[
(1-\alpha_i)w_iR(A) \ge \left(1-\alpha_i-\frac{A'-A}{w_i}\right)w_iR(A').
\]
The upper boundary deviation \(\alpha_i'=1\) gives deviating utility \(0\), so it cannot be profitable.

Thus, for each fixed pair \((\ell,u)\), the algorithm keeps exactly the values of \(\alpha_i\) that have no profitable deviation whose reachable range is described by that pair. Taking the union over all pairs therefore gives exactly \(I_i(A)\). The strict case boundaries do not remove threshold points, since each such point is included in the adjacent case as described above. Moreover, all no-deviation constraints are weak inequalities. Hence, together with the no-gap argument, this union is either empty or a closed interval. Hence the algorithm returns exactly \([L_i(A),U_i(A)]\), or \textsc{No Interval} if \(I_i(A)=\emptyset\).

We now show that the subroutine keeps exactly the values in \(I_i(A)\). First, suppose that a value \(\alpha_i\) survives all checks. Then every reachable threshold region was considered, and in each such region the subroutine checked the smallest valid deviation reaching that region. Since this deviation gives the largest utility among deviations to that region, no deviation to that region is profitable. The lower boundary deviation \(\alpha_i'=0\) was also checked, and the upper boundary deviation \(\alpha_i'=1\) gives utility \(0\), so it
cannot be profitable. Therefore principal \(i\) has no profitable valid unilateral deviation, and hence \(\alpha_i\in I_i(A)\).

For the other direction, let \(\alpha_i\in F_i(A)\setminus\mathcal I\),  where \(\mathcal I\) is the union of all surviving intervals. The two boundary values \(A-\alpha_iw_i\) and \(A+w_i(1-\alpha_i)\) determine a unique pair \((\ell,u)\), so \(\alpha_i\) belongs to exactly one enumerated case of the algorithm. For this case, the algorithm constructs precisely the values satisfying all no-deviation constraints. Since \(\alpha_i\) is not contained in the resulting interval, at least one of these constraints is violated.
Therefore there exists a profitable valid unilateral deviation, and hence \(\alpha_i\notin I_i(A)\).

There are \(O(n^2)\) pairs \((\ell,u)\), and for each pair the algorithm checks \(O(n)\) threshold values. Each check is a linear constraint in \(\alpha_i\). Therefore the running time is polynomial.
\end{claimproof}

Claim~\ref{clm:find-legal-interval} proves that the endpoints \(L_i(A)\) and \(U_i(A)\) can be computed in polynomial time. Together with the no-gap argument above, this completes the proof of Lemma~\ref{lem:weighted-interval-structure}.

\end{proof}

We can now state the main positive result for the non-symmetric setting.

\begin{theorem}
\label{thm:weighted-additive-polytime}
In the weighted additive setting, there is a polynomial algorithm that computes an optimal stable outcome or determines that no stable outcome exists.
\end{theorem}

\begin{algorithm}[tbp]
\caption{Weighted Additive Algorithm}
\label{alg:weighted-additive}
\begin{algorithmic}[1]
\Require Weights \(w_i>0\), values \(r_i>0\), costs \(c_i\ge0\)
\Ensure An optimal stable outcome \((\veca,S)\), or \textsc{No Stable Outcome}

\State \(W\gets \sum_{i\in P}w_i\)
\State \(t_i\gets c_i/r_i\) for every \(i\in P\)
\State \(T\gets \{0\}\cup\{t_i:i\in P\}\), sorted increasingly
\State Initialize an empty candidate list \(\mathcal C\)

\For{each \(A\in T\)}
    \If{\(A>W\)}
        \State \textbf{continue}
    \EndIf
    \State \(S(A)\gets \{j\in P:t_j\le A\}\)
    \State \(R(A)\gets \sum_{j\in S(A)}r_j\)
    \State \(U_C(A)\gets (W-A)R(A)\)
    \State Add \((A,S(A),R(A),U_C(A))\) to \(\mathcal C\)
\EndFor

\State Sort \(\mathcal C\) in non-increasing order of \(U_C(A)\)

\For{each candidate \((A,S(A),R(A),U_C(A))\in\mathcal C\)}
    \For{each principal \(i\in P\)}
        \State \([L_i(A),U_i(A)]\gets \textsc{FindInterval}(A,i,T)\)
        \If{\(\textsc{FindInterval}\) returns \textsc{No Interval}}
            \State \textbf{continue} to the next candidate \(A\)
        \EndIf
    \EndFor

    \If{\(\sum_{i\in P}L_i(A)w_i\le A\le \sum_{i\in P}U_i(A)w_i\)}
        \State Construct greedily \(\veca\) such that \(L_i(A)\le\alpha_i\le U_i(A)\) for every \(i\), and \(\sum_{i\in P}\alpha_iw_i=A\)
        \State \Return \((\veca,S(A))\)
    \EndIf
\EndFor

\State \Return \textsc{No Stable Outcome}
\end{algorithmic}
\end{algorithm}

\begin{proof}
We prove that Algorithm~\ref{alg:weighted-additive} returns an optimal stable outcome or correctly determines that no stable outcome exists.

First, it is enough to check the candidate values in \(T=\{0\}\cup\{t_i:i\in P\}\). The agent's maximum-reward best response at total effective level \(A\) is \(S(A)=\{j:t_j\le A\}\), so the selected subset changes only when \(A\) reaches a threshold. Suppose a stable outcome with positive company utility has total effective level \(A\notin T\). Then \(S(A)\) is unchanged if \(A\) is decreased sufficiently slightly. Since \(A>0\), some principal has \(\alpha_i>0\). That principal can slightly decrease its contract, the same subset remains implemented, and its utility strictly increases because \(R(A)>0\). This contradicts stability. Hence, every optimal stable outcome with positive company utility is represented by some \(A\in T\). If the optimal value is zero, the candidate \(A=0\) is sufficient.

For a fixed candidate \(A\), the algorithm computes the correct implemented subset and company utility. Indeed, for every contract vector \(\veca\) satisfying \(\sum_i\alpha_iw_i=A\), the company utility of the outcome \((\veca, S(A))\) is
\[
\sum_{i\in P}(1-\alpha_i)w_iR(A)=\left(\sum_{i\in P}w_i-A\right)R(A)=(W-A)R(A).
\]
Thus, for fixed \(A\), the company utility of the outcome \((\veca, S(A))\) depends only on \(A\), not on the particular contract vector realizing it.

By Lemma~\ref{lem:weighted-interval-structure} and Claim~\ref{clm:find-legal-interval}, for every candidate \(A\) and every principal \(i\), the algorithm computes exactly the interval
\([L_i(A),U_i(A)]\) of contract values for which principal \(i\) has no profitable valid unilateral deviation, assuming the other principals supply the remaining effective level.

It remains to check whether the individual intervals can realize the desired total effective level \(A\). Such a contract vector exists if and only if
\begin{equation}
\label{eq:weightedACheck}
\sum_{i\in P}L_i(A)w_i \le A \le \sum_{i\in P}U_i(A)w_i.  
\end{equation}
Condition~\eqref{eq:weightedACheck} is necessary because every feasible contract vector must satisfy \(\alpha_i\ge L_i(A)\) and \(\alpha_i\le U_i(A)\) for every \(i\). Hence its weighted sum must lie between the minimum possible sum \(\sum_{i\in P}L_i(A)w_i\) and the maximum possible sum \(\sum_{i\in P}U_i(A)w_i\).

To prove sufficiency, suppose Condition~\eqref{eq:weightedACheck} holds. Start with \(\alpha_i=L_i(A)\) for every \(i\). The weighted sum is then \(\sum_{i\in P}L_i(A)w_i\). Increase the coordinates one by one, without exceeding \(U_i(A)\), until the weighted sum becomes \(A\). The upper bound in Condition~\eqref{eq:weightedACheck} guarantees that there is enough available capacity to reach \(A\). The resulting vector satisfies \(\sum_{i\in P}\alpha_iw_i=A\) and \(\alpha_i\in[L_i(A),U_i(A)]\) for every \(i\).

Therefore, whenever the algorithm returns \((\veca,S(A))\), the subset \(S(A)\) is implemented, and every principal satisfies its no-deviation constraints. Hence the returned outcome is stable.

It remains to argue that no relevant outcome was missed. Let \((\veca,S)\) be any stable outcome, and let \(A=\sum_i\alpha_iw_i\). By the threshold argument, we only need to consider values \(A\in T\) for positive-utility outcomes, and \(A=0\) covers the zero-utility case. For such an \(A\), the subset \(S(A)\) is implemented by the same total effective level \(A\). Moreover, among all subsets implementable at \(A\), \(S(A)\) maximizes \(R(S)\). Therefore replacing \(S\) by \(S(A)\) can only increase the current utility of every principal and the company utility, while preserving the agent's implementation constraint. Moreover, since \(\veca\) is unchanged, all utilities obtainable through unilateral deviations remain unchanged.
Hence stability is preserved, and it is enough to check outcomes of the form \((\veca,S(A))\).

For each candidate \(A\), Claim~\ref{clm:find-legal-interval} gives exactly the contract values for each principal that satisfy its no-deviation constraints, and Condition~\eqref{eq:weightedACheck} is exactly the condition that these individual feasible intervals can realize the total effective level \(A\).
Hence the algorithm checks precisely all stable outcomes that need to be considered.

The candidates are scanned in non-increasing order of the correct company utility \(U_C(A)\). Thus, the first feasible candidate returned by the algorithm is optimal. If the algorithm returns \textsc{No Stable Outcome}, then every candidate value in \(T\) was infeasible. By the threshold argument above and Claim~\ref{clm:find-legal-interval}, no stable outcome with positive company utility was missed, and \(A=0\) covers the zero-value case. Hence no stable outcome exists.

Finally, the running time is polynomial. There are \(O(n)\) candidate values. For each candidate and each principal, \(\textsc{FindInterval}(A,i,T)\) runs in polynomial time by Claim~\ref{clm:find-legal-interval}. The feasibility test and the greedy construction are linear. Therefore the overall algorithm runs in polynomial time.
\end{proof}

% ===== Source: constant.tex =====
\subsection{Constant Number of Principals}
\label{sec:constant_principals}
In this section we consider the case where the number of principals is fixed. In this case, even for arbitrary reward and cost functions, the number of possible implemented subsets and deviation targets is constant. We can therefore enumerate them and reduce both implementation and stability to a constant number of systems of linear constraints. This gives the following polynomial time result.

\begin{theorem} \label{thm:constant-number-principals} Fix \(k\in\mathbb{N}\). Given an instance with \(|P|=k\), arbitrary reward functions  $f_i:2^P\to \mathbb{R}_{\ge 0}$ for every \(i\in P\), and an arbitrary cost function \(c:2^P\to \mathbb{R}_{\ge 0}\), where all values are rational and polynomially encoded, there is a polynomial time algorithm that computes an optimal stable outcome or determines that no stable outcome exists.
\end{theorem}

\begin{proof} 
Assume that \(k=|P|\) is fixed. We assume that all numerical input values are rational and polynomially encoded. 
We are given arbitrary non-negative reward functions \(f_i:2^P\to\mathbb{R}_{\ge 0}\), for every \(i\in P\), and an arbitrary cost function \(c:2^P\to\mathbb{R}_{\ge 0}\). 
Since \(k\) is fixed, the number of subsets of \(P\) is constant. 
The algorithm enumerates the subset \(S\subseteq P\) implemented by the agent. 
For a fixed \(S\), we add the agent implementation constraints 
\[ \sum_{i\in P}\alpha_i f_i(S)-c_S \ge \sum_{i\in P}\alpha_i f_i(T)-c_T \qquad \forall T\subseteq P, \] 
together with \(0\le \alpha_i\le 1\) for every \(i\in P\). 
These constraints are linear in \(\veca\), because \(S\) and \(T\) are fixed. 
It remains to encode the principals' equilibrium constraints. 
Fix a principal \(i\in P\) and a possible deviation target \(S'\subseteq P\). 
Let \(\alpha'_i\in[0,1]\) be the contract chosen by principal \(i\) after the deviation, while all other principals keep their contracts fixed. The condition that \(S'\) is implemented after this deviation is 
\[ \alpha'_i f_i(S')+\sum_{j\ne i}\alpha_j f_j(S')-c_{S'} \ge \alpha'_i f_i(T)+\sum_{j\ne i}\alpha_j f_j(T)-c_T \qquad \forall T\subseteq P. \] 
Equivalently, 
\[ \alpha'_i\bigl(f_i(S')-f_i(T)\bigr) \ge c_{S'}-c_T - \sum_{j\ne i}\alpha_j\bigl(f_j(S')-f_j(T)\bigr) \qquad \forall T\subseteq P. \]
For each fixed \(T\), this inequality gives one of three types of constraints on \(\alpha'_i\).

If \(f_i(S')-f_i(T)>0\), it gives the lower bound 
\( \alpha'_i \ge \frac{ c_{S'}-c_T-\sum_{j\ne i}\alpha_j(f_j(S')-f_j(T)) }{ f_i(S')-f_i(T) }. \) 

If \(f_i(S')-f_i(T)<0\), it gives the upper bound 
\( \alpha'_i \le \frac{ c_{S'}-c_T-\sum_{j\ne i}\alpha_j(f_j(S')-f_j(T)) }{ f_i(S')-f_i(T) }. \)

If \(f_i(S')-f_i(T)=0\), then the constraint does not depend on \(\alpha'_i\), and it becomes the linear condition 
\( c_{S'}-c_T - \sum_{j\ne i}\alpha_j\bigl(f_j(S')-f_j(T)\bigr) \le 0. \)

Together with \(0\le \alpha'_i\le 1\), these inequalities define an interval of valid values of \(\alpha'_i\) that induce \(S'\). This interval may be empty. The lower bounds include \(0\), and the upper bounds include \(1\). 
For each pair \((i,S')\), the algorithm enumerates one of the following cases. 

\(S'\) cannot be induced by principal \(i\): The algorithm enumerates all possible ways in which this interval can be empty. This can happen in one of two ways: 
Either one of the zero-coefficient constraints is violated, namely for some \(T\subseteq P\) with \(f_i(S')=f_i(T)\), \( c_{S'}-c_T - \sum_{j\ne i}\alpha_j\bigl(f_j(S')-f_j(T)\bigr) > 0 \) (so no value of \(\alpha'_i\) can satisfy the implementation constraint against this \(T\)). Or, one lower bound is larger than one upper bound. That is, for some lower-bound expression \(L(\veca)\) and some upper-bound expression \(U(\veca)\), the algorithm adds \( L(\veca)>U(\veca). \) 
\footnote{As standard, strict inequalities in linear programs can be handled by adding a sufficiently small rational constant based on the input bit precision, see~\cite{goberna2003linear}.}
Then no value of \(\alpha'_i\) can satisfy all bounds. 

In this case, principal \(i\) cannot validly induce \(S'\), so no equilibrium constraint is needed for this target. 

\(S'\) can be induced by principal \(i\): The algorithm guesses which lower bound is the largest lower bound. Denote this bound by \(L_{i,S'}(\veca)\). 
The algorithm adds the constraints saying that:  all zero-coefficient constraints hold, every lower bound is at most \(L_{i,S'}(\veca)\) and \(L_{i,S'}(\veca)\) is at most every upper bound. 

These are all linear constraints in \(\alpha\). They imply that the interval of valid deviations to \(S'\) is nonempty, and that \(L_{i,S'}(\veca)\) is the smallest valid value of \(\alpha'_i\) that induces \(S'\). 
Since principal \(i\)'s utility after inducing \(S'\) is \( (1-\alpha'_i)f_i(S'), \) and \(f_i(S')\ge 0\), the best deviation to \(S'\) is obtained by choosing the smallest valid \(\alpha'_i\). 
Therefore, in this case, it is enough to rule out the deviation \(\alpha'_i=L_{i,S'}(\veca)\).
The algorithm adds the equilibrium constraint \( (1-\alpha_i)f_i(S) \ge (1-L_{i,S'}(\veca))f_i(S'). \)
After the active lower bound is fixed, this is linear in \(\alpha\). 
The algorithm is summarized below. 

\begin{algorithm}[tbp] 
\caption{Constant Number of Principals} 
\label{alg:constant-number-principals} 
\begin{algorithmic}[1] 
\Require Principals \(P\), reward functions \(f_i:2^P\to\mathbb{R}_{\ge 0}\), costs \(c_S\) 
\Ensure A subset \(S\) and contract vector $\veca$, or \textsc{No Stable Outcome} 
\State Initialize the best solution to be empty. 
\For{every subset \(S\subseteq P\)}  
    \For{every full choice of deviation cases for all pairs \((i,S')\)} 
        \State Start a linear program. 
        \State Add the agent implementation constraints for \(S\): \[ \sum_{i\in P}\alpha_i f_i(S)-c_S \ge \sum_{i\in P}\alpha_i f_i(T)-c_T \qquad \forall T\subseteq P. \] 
        \State Add \(0\le \alpha_i\le 1\) for every \(i\in P\). 
        \For{every principal \(i\in P\)} 
            \For{every possible deviation target \(S'\subseteq P\)} 
 \State Use the option chosen for this pair \((i,S')\).

            \If{the chosen option says that \(S'\) cannot be induced}
                \State Add the chosen linear reason proving that no valid
                \(\alpha'_i\in[0,1]\) can induce \(S'\).
            \Else
                \State Let \(L_{i,S'}(\alpha)\) be the chosen lower bound that
                defines the smallest valid \(\alpha'_i\).
                \State Add the constraints saying that all zero-coefficient
                constraints hold.
                \State Add the constraints saying that every lower bound is at
                most \(L_{i,S'}(\alpha)\).
                \State Add the constraints saying that
                \(L_{i,S'}(\alpha)\) is at most every upper bound.
                \State Add
                \[
                (1-\alpha_i)f_i(S)
                \ge
                (1-L_{i,S'}(\alpha))f_i(S').
                \]
            \EndIf
            \EndFor 
        \EndFor 
        \State Solve the resulting linear program with objective \[ \max_{\alpha} \sum_{i\in P}(1-\alpha_i)f_i(S). \] 
        \If{the linear program is feasible and its value is larger than the current best solution} 
        \State Store this solution. 
        \EndIf 
    \EndFor 
\EndFor 
\If{no feasible solution was stored} 
    \State \Return \textsc{No Stable Outcome} 
\Else 
    \State \Return the best stored solution. 
\EndIf 
\end{algorithmic} 
\end{algorithm} 

We now prove correctness. 
First, consider any solution returned by the algorithm. The implementation constraints ensure that the returned subset \(S\) is implemented by the agent. 
Fix a principal \(i\) and a deviation target \(S'\). If the algorithm chose the first case, then the added condition proves that no valid \(\alpha'_i\in[0,1]\) can induce \(S'\). 
If the algorithm chose the second case, then \(L_{i,S'}(\veca)\) is the smallest valid value that induces \(S'\). 
Since the deviating utility \((1-\alpha'_i)f_i(S')\) is maximized by the smallest valid \(\alpha'_i\), the equilibrium constraint added by the algorithm rules out the best deviation to \(S'\). 
Thus no principal has a profitable valid deviation to any target \(S'\), and the returned outcome is stable. 

Conversely, let \((\veca,S)\) be an optimal stable outcome. The algorithm enumerates the subset \(S\). For every principal \(i\) and every target \(S'\), the interval of valid values of \(\alpha'_i\) that induce \(S'\) is either empty or nonempty. 
If it is empty, then either a zero-coefficient constraint fails or some lower bound is larger than some upper bound, so one of the first case choices is correct. 
If it is nonempty, then one of the lower bounds is the largest lower bound, so one of the second case choices is correct. 
Therefore, \((\veca,S)\) belongs to one of the enumerated cases. For that case, all implementation constraints hold. The equilibrium constraints also hold because \((\veca,S)\) is stable. Hence the corresponding linear program is feasible and has objective value equal to the company utility of \((\veca,S)\). 
Since the algorithm stores the best feasible solution over all subsets and all case choices, it returns an optimal stable outcome.  If no feasible solution is found, then by the same completeness argument no stable outcome exists.

Finally, since \(k\) is fixed, the number of subsets \(S\), principals \(i\), deviation targets \(S'\), lower bounds, upper bounds, and case choices is constant. For each case, the algorithm solves one linear program of polynomial size. Therefore, the algorithm runs in polynomial time. \end{proof}

% ===== Source: discussion.tex =====
\newpage
\section{Discussion}
\label{sec:discussion}

Our results provide a first computational study of stable multi-principal combinatorial contracts and reveal several differences from the classical single-principal and combinatorial contracts settings. They also leave a number of natural questions for future work.

\begin{itemize}
    \item Existence of stable outcomes:
    Stable outcomes do not always exist. It would be interesting to identify classes of reward and cost functions for which existence is guaranteed, in either the symmetric or non-symmetric setting.

    \item Multiplicative approximation and relaxed stability:
    Our approximation result for the symmetric setting in Theorem~\ref{thm:relaxed-stability-approx} is additive. %
    Can one instead obtain a multiplicative approximation to the optimal company utility, possibly together with a suitable multiplicative relaxation of the stability requirement?

    \item Approximability in the non-symmetric setting:
    For non-symmetric additive rewards, computing an optimal stable outcome is weakly NP-hard. Does this problem admit a PTAS or FPTAS, or can stronger hardness-of-approximation results be obtained?

    \item Alternative notions of stability:
    Our model uses a particular notion of robust stability based on unilateral deviations. Studying alternative equilibrium concepts, such as optimistic or pessimistic leader-follower Nash equilibria~\cite{hu2015multi} and correlated Stackelberg equilibria~\cite{yu2022learning}, and their effect on existence and computational tractability is a natural direction for future work. %
\end{itemize}

\section*{Acknowledgments}
This work was supported by the European Research Council (ERC) under the European Union’s Horizon Europe research and innovation program (grant agreement No. 101077862, project ALGOCONTRACT), by the Israel Science Foundation (grant No. 3331/24), and by the NSF-BSF (grant No. 2021680). It was further supported by a Google Research Scholar Award, a Microsoft AIEI Fellowship, and an AISI Alignment Project Grant.

\section*{AI Disclosure}
We used ChatGPT to assist with rephrasing, editing, clarifying, and verifying mathematical arguments and summarizing related literature. 
It also assisted in the approximation proof in Section~\ref{subsec:relaxed-stability}.
The authors verified the correctness and originality of all content including references.

\bibliography{references}

\end{document}